# Electron energy flow in collisional plasma: fluid closures and kinetic description

Vladimir I. Kolobov

The University of Alabama in Huntsville, Huntsville, AL 35899, USA

vik0001@uah.edu

(Dated: 15 December 2026)

Abstract. We analyze electron energy transport in weakly ionized collisional plasma using angular moments of the electron distribution function rather than velocity moments with a closure of the moment chain. The first two angular moments give a Fokker–Planck (FP) kinetic equation for the isotropic part of the distribution function in the phase space of position and energy, in which the particle and energy fluxes of the fluid models are the two lowest energy moments of one energy-resolved flux. The energy-flux closures form a family defined by four integrals of the local distribution function. For a non-Maxwellian electron energy distribution function (EEDF), the energy flux contains terms that are commonly neglected; we call the closure that retains them the Allis closure. We examine the importance of these terms for the positive column in atomic and molecular gases, a capacitively coupled discharge, and plasma stratification in noble gases. In the nitrogen column, the fluid model with the Allis closure reproduces the axial field, density, and potential, but the maximum radial energy flow (flux times radius) is up to 2.6 times the kinetic one. In the capacitive discharge, the fluid closures overestimate the bulk heat flux by one to two orders of magnitude. In fluid models of the argon column, ionization waves arise from two mechanisms: the density-gradient term in the energy flux at low currents, and the nonlinear dependence of the ionization rate on electron density at higher currents. In a periodic column, the fluid wave with tabulated transport coefficients has the growth rate and amplitude obtained with the FP solver, which resolves the energy flow in phase space, but its phase velocity is four to five times lower. The validity of the fluid description depends on the ratio of the plasma's spatial and temporal scales to the electron energy-relaxation length and time, which depend on kinetic energy and ionization degree.

## 1. Introduction

Electrons in gas discharge plasmas are described by kinetic or fluid models. Fluid models are obtained from velocity moments of the Boltzmann equation, and the chain of moment equations must be closed by an assumption about the distribution function [1]. An alternative is to use angular moments of the electron distribution function (EDF). In a collisional plasma, elastic collisions with neutrals make the EDF nearly isotropic, and the first two angular moments in velocity space, the isotropic part $f_0$ and a vector part $f_1$, are sufficient. The simplest set of equations for these two moments results in a Fokker–Planck kinetic equation for $f_0$ in the phase space of position and energy. This equation retains the EDF's energy dependence, and the fluid equations follow from it by integrating over energy. Figure 1 shows the hierarchy of models for electrons assuming the momentum relaxation frequency in collisions with neutrals $\nu_m$ exceeds the energy relaxation frequency in these collisions $\nu_\varepsilon$.

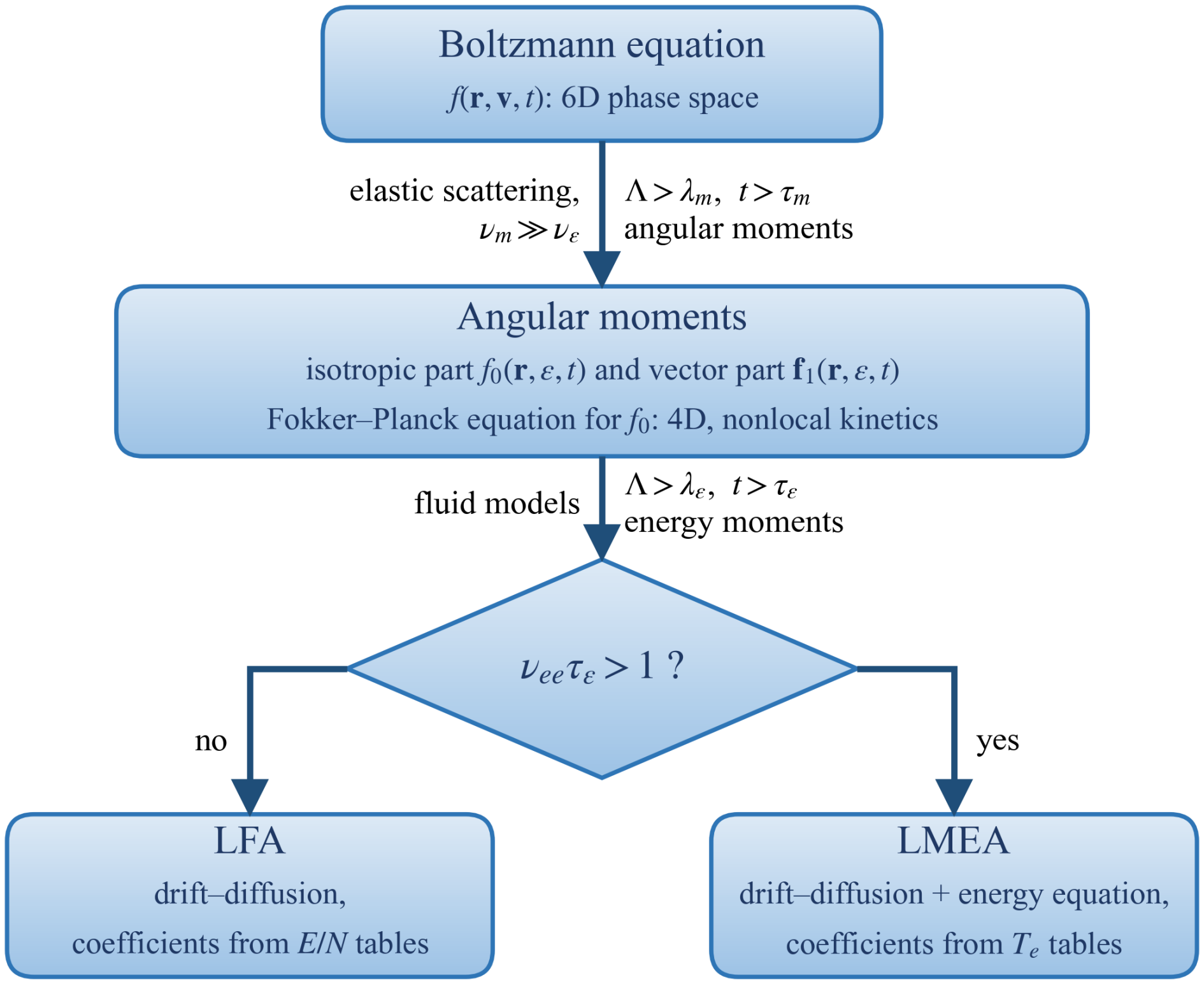

Figure 1. Hierarchy of electron transport models by their characteristic scales. Angular moments reduce the Boltzmann equation for $f(\boldsymbol{r}, \boldsymbol{v})$ in the six-dimensional $(\boldsymbol{r}, \boldsymbol{v})$ phase space to a set of two equations for isotropic $f_0$ and vector parts, when the spatial and temporal scales exceed the mean free path $\lambda_m$ and time $\tau_m$. Energy moments reduce it further to fluid equations when the spatial and temporal scales ($\Lambda$ and t) exceed the energy relaxation length $\lambda_\varepsilon$ and time $\tau_\varepsilon$. Coulomb collisions Maxwellize the body of the EEDF (at $\nu_{ee}\tau_\varepsilon > 1$) and justify the use of fluid models with an electron energy equation. LFA: local field approximation; LMEA: local mean energy approximation.

The key parameters that select the model are the ratios of the spatial and temporal scales of the plasma to the electron energy relaxation length $\lambda_\varepsilon$ and time $\tau_\varepsilon$. Both depend on electron kinetic energy and ionization degree. Slow electrons, which lose energy only in elastic collisions with atoms, have the longest relaxation length (and time). Coulomb interactions among electrons shorten the relaxation length of slow electrons, making the fluid description adequate at high ionization degrees. At low ionization degree and low pressure, the EDF is nonlocal, and the fluxes of particles and energy at a given point are not determined by the local values of the density, the mean energy, and their gradients.

Fluid models of gas discharges describe electrons using balance equations for density and mean energy, closed by expressions for the particle and energy fluxes. For a Maxwellian electron energy distribution function (EEDF), the closure is classical: the energy flux consists of convection with the electron flux and heat conduction along the temperature gradient. In weakly ionized plasma, the EEDF is rarely Maxwellian, and the four transport coefficients of the two fluxes become independent. The energy flux then acquires a term proportional to the density gradient (the thermoelectric, or Dufour, term), which has been identified as a cause of pattern formation and stratification in fluid models of low-temperature plasmas [2–7].

The complete form of the energy flux has been known for a long time. Allis [8] wrote both fluxes with four coefficients obtained from the EEDF, and Pekárek, Mašek, and Rohlena [9] used an energy flux with a density-gradient term in their 1970 theory of ionization waves. Rohlena and Skullerud [10] derived it from the inhomogeneous Boltzmann equation. The closure, with the coefficients of the homogeneous EEDF evaluated at the local mean energy, is now commonly called the local mean energy approximation (LMEA). However, most users of the LMEA neglect the additional terms described in [8–13]: they set the energy mobility and energy diffusion coefficient equal to 5/3 of the electron values, as for a Maxwellian EEDF with constant collision frequency, which removes the density-gradient term for any EEDF (Section 8). The term is retained, often without being noticed, when the two energy coefficients are taken from a Boltzmann solver in the form recommended in [14]. Boeuf [2–4] used this form and identified the term. In recent years, interest in this term has returned from two directions: in fluid models of stratification, where its negative coefficient in noble gases was identified as the cause of the instability [2–4, 7], and in the analysis of energy transport in kinetic simulations of capacitive discharges, where the heat flux was found to be unrelated to the temperature gradient [15, 16] and the non-local terms of its transport equation were found to be important at low pressure [17].

This work has two aims. First, we compare the closures of the electron energy flux used in the fluid theory of ionization waves [9], in the transport theory of Rohlena and Skullerud [10], in the nonlocal moment method of Ingold [12], in the recent models of Boeuf [2–4], and in our fluid solvers [18]. We show that these closures form one family defined by four integrals of the homogeneous EEDF, and that the density-gradient term was already contained in the transport coefficients of Růžička, Rutscher, and Pfau [11] and in the theory of Pekárek, Mašek, and Rohlena [9]. Second, we examine the limits of this family. The first-order theories of Aleksandrov et al. [19–21] and Rohlena and Skullerud [10] show how the coefficients change when gradients modify the EEDF, but neither theory offers an obvious way to treat a two-dimensional plasma in which the heating field and the confining ambipolar field have different directions. We argue that in such a plasma the flow of electron energy should be described by a kinetic model for the angular moments of the distribution function, in which the energy-resolved flux is computed.

The paper is organized as follows. Section 2 gives the kinetic basis. Sections 3 and 4 compare the fluid closures and the first-order theories. Section 5 describes the energy flow in the kinetic model, and Section 6 reviews the published comparisons. Section 7 contains four demonstration cases. For the positive column in atomic and molecular gases, we show the particle and energy flow in phase space and compare the energy flux with the traditional and Allis closures of Section 3. For the capacitively coupled discharge, we compare the two-stream and Lorentz closures of the angular moments and show the temporal and spatial nonlocality, as well as the effect of Coulomb collisions on slow electrons. We first consider plasma stratification in fluid models of a discharge tube with electrodes, and then kinetic and fluid solutions for moving striations in a column with periodic boundary conditions. Section 8 discusses the results.

## 2. Kinetic basis: angular moments of the distribution function

In a weakly ionized collisional plasma, the electron distribution function is close to isotropic, and the two-term expansion in angular moments (the Lorentz model) is used,

$$f(\mathbf{r}, \mathbf{v}, t) = f_0(\mathbf{r}, \varepsilon, t) + \frac{\mathbf{v}}{v} \cdot \mathbf{f}_1(\mathbf{r}, \varepsilon, t), \tag{1}$$

where $\varepsilon$ is the kinetic energy and $f_0$ is normalized to the electron density,

$$n_e = \int_0^\infty \varepsilon^{1/2} f_0 \, d\varepsilon, \qquad n_e \langle \varepsilon \rangle = \int_0^\infty \varepsilon^{3/2} f_0 \, d\varepsilon. \tag{2}$$

With this normalization, $f_0$ is the electron energy probability function (EEPF), and the EEDF is $\varepsilon^{1/2} f_0$. We use the term EEDF for the distribution of electrons over energy in general and EEPF where $f_0$ itself is shown. The first moment $f_1$ is expressed through $f_0$, and the kinetic equation for $f_0$ takes the form of a conservation law in the phase space $(r, \varepsilon)$,

$$\varepsilon^{1/2} \frac{\partial f_0}{\partial t} + \nabla \cdot \boldsymbol{\mathcal{I}}_r + \frac{\partial \mathcal{I}_\varepsilon}{\partial \varepsilon} = C_0, \tag{3}$$

where $C_0$ denotes inelastic collisions, and the components of the flux are

$$\boldsymbol{\mathcal{I}}_r = -\varepsilon^{1/2} \mathcal{D}_r \left( \nabla f_0 - eE \, \frac{\partial f_0}{\partial \varepsilon} \right), \quad \mathcal{I}_\varepsilon = -eE \cdot \boldsymbol{\mathcal{I}}_r - \varepsilon^{1/2} \mathcal{B}_\varepsilon f_0, \tag{4}$$

$$\mathcal{D}_r(\varepsilon) = \frac{1}{3} \left( \frac{2\varepsilon}{m} \right)^{1/2} \frac{1}{N \sigma_m(\varepsilon)}. \tag{5}$$

Here $\boldsymbol{\mathcal{I}}_r$ is the spatial flux of electrons with energy $\varepsilon$, $\mathcal{I}_\varepsilon$ is the flux along the energy axis, $\boldsymbol{E}$ is the electric field, $N$ is the gas density, $\sigma_m$ is the momentum-transfer cross section, which defines the spatial diffusion coefficient in Eq. (5), and $\mathcal{B}_\varepsilon$ describes the energy loss in elastic collisions. The fluid fluxes of particles and energy are the two lowest energy moments of the same spatial flux,

$$\boldsymbol{\Gamma}_e = \int_0^\infty \boldsymbol{\mathcal{I}}_r \, d\varepsilon, \quad \boldsymbol{h}_e = \int_0^\infty \varepsilon \, \boldsymbol{\mathcal{I}}_r \, d\varepsilon, \tag{6}$$

and the integration of Eq. (3) with the weights 1 and $\varepsilon$ gives the balance equations

$$\frac{\partial n_e}{\partial t} + \nabla \cdot \boldsymbol{\Gamma}_e = \nu_{\text{ion}} n_e, \quad \frac{\partial (n_e \langle \varepsilon \rangle)}{\partial t} + \nabla \cdot \boldsymbol{h}_e = -eE \cdot \boldsymbol{\Gamma}_e - n_e W_s, \tag{7}$$

where $\nu_{\text{ion}}$ is the ionization frequency and $W_s$ is the rate of collisional energy loss per electron. Equations (7) are exact within the two-term approximation. A fluid model is obtained when the fluxes (6) are expressed through $n_e$, the mean energy, and their gradients. This requires that the spatial and temporal scales of the plasma exceed the energy relaxation length $\lambda_\varepsilon = (\mathcal{D}_r \tau_\varepsilon)^{1/2}$ and time $\tau_\varepsilon = 1/\nu_\varepsilon$, where $\nu_\varepsilon = \varkappa \nu_m + \nu^*$ is the frequency of energy relaxation in collisions with neutrals, the sum of the frequencies of energy loss in elastic collisions ($\varkappa = 2m/M$, where $m$ and $M$ are the masses of the electron and the atom, and $\nu_m$ is the momentum-transfer frequency) and of inelastic collisions. Collisions among electrons, with the frequency $\nu_{ee}$, add to it: the total frequency of energy relaxation is $\nu_\varepsilon + \nu_{ee}$, and the relaxation length becomes $\lambda_\varepsilon/(1 + \nu_{ee} \tau_\varepsilon)^{1/2}$. These quantities depend on the electron energy; for elastic losses alone, $\lambda_\varepsilon = \lambda_m/(3\varkappa)^{1/2}$.

The operator in Eq. (4) acts along the lines of constant total energy. In the variables $(\mathbf{r}, \mathcal{E})$, with $\mathcal{E} = \varepsilon - e\varphi(\mathbf{r})$ and $\mathbf{E} = -\nabla\varphi$, the spatial flux becomes

$$\boldsymbol{\mathcal{J}}_r = -\varepsilon^{1/2} \mathcal{D}_r \, \nabla f_0|_{\mathcal{E}}, \quad \varepsilon = \mathcal{E} + e\varphi(r), \tag{8}$$

so that the electric field does not appear in the transport operator. This property is the basis of the nonlocal approach [22, 23]: the confining part of the field defines the region accessible to electrons with a given total energy, and the heating part enters through the diffusion in energy.

## 3. Fluid closures of the energy flux

### 3.1. The local mean energy approximation

All fluid models considered below assume that the shape of the EEDF at each point is that of a spatially homogeneous plasma with the same mean energy,

$$f_0(r, \varepsilon, t) = n_e(r, t) \, F_0(\varepsilon; \langle \varepsilon \rangle(r, t)), \quad \int_0^\infty \varepsilon^{1/2} \, F_0 \, d\varepsilon = 1. \tag{9}$$

This is the local mean energy approximation (LMEA). Růžička, Rutscher, and Pfau [11] used it with the EEDF of the homogeneous field calculated in [24] to obtain the coefficients of the particle and energy fluxes in the limit of small gradients, and Rohlena and Skullerud [10] called the resulting equations quasihomogeneous. Substitution of Eq. (9) into Eqs. (4) and (6) gives the two fluxes in the drift-diffusion form [8, 12],

$$\mathbf{\Gamma}_e = -n_e b_e \mathbf{E} - \nabla(n_e D_e), \qquad \mathbf{h}_e = -n_e b_\varepsilon \langle \varepsilon \rangle \mathbf{E} - \nabla(n_e D_\varepsilon \langle \varepsilon \rangle), \tag{10}$$

with four coefficients, which are integrals of the homogeneous EEDF,

$$b_e = -e \int_0^\infty \varepsilon^{1/2} \mathcal{D}_r \frac{\partial F_0}{\partial \varepsilon} \, d\varepsilon, \quad D_e = \int_0^\infty \varepsilon^{1/2} \mathcal{D}_r F_0 \, d\varepsilon, \tag{11}$$

$$b_\varepsilon = -\frac{e}{\langle \varepsilon \rangle} \int_0^\infty \varepsilon^{3/2} \mathcal{D}_r \frac{\partial F_0}{\partial \varepsilon} \, d\varepsilon, \quad D_\varepsilon = \frac{1}{\langle \varepsilon \rangle} \int_0^\infty \varepsilon^{3/2} \mathcal{D}_r F_0 \, d\varepsilon. \tag{12}$$

Here $b_e$ is the electron mobility, $D_e$ is the diffusion coefficient, and $b_\varepsilon$ and $D_\varepsilon$ are the energy mobility and the energy diffusion coefficient in the terminology of Hagelaar and Pitchford [14]. The coefficients of thermoelectricity and heat diffusion of Allis [8] are $b_\varepsilon \langle \varepsilon \rangle$ and $D_\varepsilon \langle \varepsilon \rangle$. Eliminating the electric field between the two fluxes, one obtains the three-term form of Rohlena and Skullerud [10],

$$\mathbf{h}_e = \zeta \langle \varepsilon \rangle \mathbf{\Gamma}_e - \frac{b_e \langle \varepsilon \rangle}{e} \left( \xi \langle \varepsilon \rangle \nabla n_e + \delta \, n_e \nabla \langle \varepsilon \rangle \right), \tag{13}$$

$$\mathbf{\Gamma}_e = -n_e b_e \left( \mathbf{E} + \frac{\alpha \langle \varepsilon \rangle}{e} \frac{\nabla n_e}{n_e} + \frac{\gamma}{e} \nabla \langle \varepsilon \rangle \right), \tag{14}$$

with five dimensionless coefficients,

$$\alpha = \frac{e D_e}{b_e \langle \varepsilon \rangle}, \quad \gamma = \frac{e}{b_e} \frac{d D_e}{d \langle \varepsilon \rangle}, \quad \zeta = \frac{b_\varepsilon}{b_e}, \tag{15}$$

$$\xi = \frac{e}{b_e \langle \varepsilon \rangle} \left( D_\varepsilon - \frac{b_\varepsilon}{b_e} D_e \right), \qquad \delta = \frac{e}{b_e \langle \varepsilon \rangle} \left( \frac{d(D_\varepsilon \langle \varepsilon \rangle)}{d \langle \varepsilon \rangle} - \frac{b_\varepsilon \langle \varepsilon \rangle}{b_e} \frac{d D_e}{d \langle \varepsilon \rangle} \right). \tag{16}$$

The first term of the energy flux in Eq. (13) is the convection of energy with the electron flux, the second term is the energy flux driven by the density gradient, and the third term is heat conduction. The coefficient $\alpha$ is the Einstein ratio, and $\gamma$ describes thermal diffusion. In the terminology of irreversible thermodynamics, $\xi$ is the Dufour coefficient and $\gamma$ is the Soret coefficient. The coefficient of the density gradient used by Boeuf [2–4] is $b_e \langle \varepsilon \rangle^2 \xi / e$, and the term of Ingold [12] proportional to $b_\varepsilon / b_e - D_\varepsilon / D_e$ is the same term with the opposite sign convention. In what follows, we call Eq. (13) with the coefficients of Eqs. (11) and (12) the Allis closure, and we call the traditional closure the energy flux obtained when the energy mobility and the energy diffusion coefficient are set equal to 5/3 of the electron ones. It consists of convection with the electron flux and heat conduction according to Fourier's law and is exact for a Maxwellian EEDF with constant collision frequency.

The names of the coefficients differ between authors. Rohlena and Skullerud [10] call $\gamma$ the thermal diffusion coefficient and $\xi$ the Soret coefficient. In irreversible thermodynamics, the Soret effect is thermal diffusion, the flux of particles driven by the temperature gradient, and the flux of energy driven by the density gradient is the Dufour effect (the diffusion thermoeffect). The coefficient $\xi$ of [10] is therefore the Dufour coefficient, and the Soret coefficient is their $\gamma$. Later papers on plasma stratification call the density-gradient term of the energy flux the Dufour term [7]. For nitrogen at 57 to 141 Td, the Dufour coefficient printed in [10] is −0.11 to −0.16 across the field and changes sign along the field (0.16 to −0.04).

The physical meaning of the density-gradient term follows from Eqs. (6) and (13),

$$\boldsymbol{h}_e - \zeta\langle\varepsilon\rangle\boldsymbol{\Gamma}_e = \int_0^\infty (\varepsilon - \zeta\langle\varepsilon\rangle)\ \boldsymbol{\mathcal{J}}_r\, d\varepsilon. \tag{17}$$

The heat flux is the difference between the fluxes of electrons with energies above and below $\zeta\langle\varepsilon\rangle$. In a density gradient at constant mean energy, electrons of all energies diffuse in the same direction, and the heat flux vanishes only if the energy dependence of the diffusion matches the weight in Eq. (17). This is the case for a Maxwellian EEDF, for which $\xi = 0$ with any dependence of the cross section on energy. For a Maxwellian EEDF and constant collision frequency, $\alpha = \gamma = 2/3$, $\zeta = 5/3$ and $\delta = 10/9$, which is the traditional closure, with the factor 5/2 in units of temperature. For a Maxwellian EEDF and constant mean free path, $\alpha = 2/3$, $\gamma = 1/3$, $\zeta = 4/3$ and $\delta = 8/9$.

For constant collision frequency and arbitrary EEDF, $\alpha = 2/3$ and $\zeta = 5/3$, and the Dufour coefficient is determined by the second energy moment,

$$\xi = \frac{2}{3}\ \frac{\langle\varepsilon^2\rangle}{\langle\varepsilon\rangle^2} - \frac{10}{9}, \tag{18}$$

which gives $\xi = -0.20$ for an EEDF of the Druyvesteyn shape, $F_0 \propto exp(-\varepsilon^2/{\varepsilon_0}^2)$. This shape is the Davydov–Allis EEDF of the elastic energy balance for a constant mean free path; with the constant mean free path itself instead of the constant collision frequency, $\xi = -0.25$ (Section 3.2). An EEDF with a depleted tail has $\xi < 0$, and the density-gradient term carries energy toward the density maxima.

## 3.2. Published models

Table 1 compares the models. Pekárek, Mašek, and Rohlena [9] wrote the energy flux of their theory of ionization waves as the product of the energy density and a velocity of energy transport, which has the same form as the drift velocity but different coefficients of the density and energy gradients. The authors identified the difference of the two density-gradient coefficients as “an additional energy transport along the density gradient vanishing in the Maxwellian case”. With the coefficients of the Druyvesteyn distribution taken from [11] (cross section proportional to the energy to the power 1/6), this difference is −0.30 in their notation and −0.287 in Table 1 of [11]. The density-gradient term of the energy flux was therefore written and named in the fluid theory of striations of 1970. Růžička, Rutscher, and Pfau [11] gave it in the same year for the energy flux at zero current. This flux contains a term proportional to the density gradient, which vanishes for a Maxwellian EEDF, and their coefficients for the Druyvesteyn distribution, −0.260 for a constant cross section and −0.206 for a constant collision frequency in units of their temperature parameter, correspond to −0.25 and −0.20 in units of the mean energy. Pekárek, Mašek, and Rohlena found that the ion-guided wave is unstable at low currents with the Druyvesteyn EEDF without stepwise ionization, whereas for a Maxwellian EEDF, amplification at higher currents requires stepwise ionization. They did not separate the role of the density-gradient term from that of the reduced convection and conduction. Boeuf [4] made this separation: when the coefficient is set to zero in the linearized kinetic model, the instability disappears.

Tsendin [25] calculated the electron fluxes for the EEDF formed under the inelastic energy balance of electrons, when the energy loss in elastic collisions is negligible below the excitation threshold (the non-exponential EEDF). For this EEDF, the thermal diffusion disappears, the thermal conductivity is zero [1], and the heat flux proportional to the density gradient becomes important [25]. However, Tsendin did not use this term or discuss energy flow in his theory of kinetic striations at low currents [26], precisely because these conditions require the kinetic treatment, and any fluid model could be inaccurate and misleading.

For a cross section approximated by a power law, $\sigma_m \propto \varepsilon^s$, the coefficients of Eq. (13) for this EEDF are obtained in closed form. Below the excitation threshold $\varepsilon_1$ electrons do not lose energy, the flux along the energy axis is constant, and the EEDF vanishes at the threshold (black-wall approximation),

$$F_0(\varepsilon) \propto \int_{\varepsilon}^{\varepsilon_1} \frac{d\varepsilon'}{\varepsilon'^{1/2}\mathcal{D}_r(\varepsilon')} \propto \int_{\varepsilon}^{\varepsilon_1} \frac{\sigma_m(\varepsilon')}{\varepsilon'} \, d\varepsilon' \propto \frac{\varepsilon_1^s - \varepsilon^s}{s}. \tag{18a}$$

For $s = 0$, $F_0(\varepsilon) \propto \ln(\varepsilon_1/\varepsilon)$, the form used for neon in [1]. The shape of this EEDF does not depend on the electric field. The mean energy is a fixed fraction of the threshold, so that the gradient of the mean energy is absent, and $\gamma = \delta = 0$. The remaining coefficients are

$$\zeta = \frac{5(2s+5)}{6(2s+3)}, \qquad \langle\varepsilon\rangle = \frac{\varepsilon_1}{2\zeta}, \qquad \alpha = \frac{\zeta}{2-s}, \tag{18b}$$

$$\xi = -\frac{(1+s)\zeta^2}{3(2-s)(3-s)}. \tag{18c}$$

For constant collision frequency ($s = -1/2$), these expressions give $\alpha = 2/3$ and $\zeta = 5/3$, in agreement with the general result, and $\xi = -10/189$, in agreement with Eq. (18). For constant cross section ($s = 0$), they give $\zeta = 25/18$, $\langle\varepsilon\rangle = 0.36\,\varepsilon_1$, $\alpha = 25/36$ and $\xi = -625/5832 = -0.107$. The Dufour coefficient is negative for $s > -1$, and its magnitude increases with s. Below the excitation threshold, the momentum-transfer cross section is approximated by $\sigma_m \propto \varepsilon^{-1/2}$ in helium, $\sigma_m = const$ in neon, and $\sigma_m \propto \varepsilon$ in argon, which gives $\xi = -0.053$, −0.11 and −0.45, and a mean energy of 0.30, 0.36 and 0.43 of the threshold (5.9, 6.0 and 5.0 eV); Table 2 lists the argon values. These are the power laws of [1]. The density-gradient term of the energy flux is therefore small in helium and large in argon. Numerical integration of Eq. (18a) with the tabulated cross sections gives $\xi = -0.08$ for helium, −0.22 for neon and −0.54 to −0.68 for argon. The tabulated cross section of neon increases with energy below the threshold, and its Dufour coefficient is twice that of the constant cross section.

The second limiting case is the EEDF formed by the balance of heating and energy loss in quasi-elastic collisions (the Davydov–Allis EEDF). Aleksandrov et al. [27] used it as the model case of their transport theory. For a momentum-transfer cross section $\sigma_m \propto \varepsilon^s$ and a fraction of energy lost per collision proportional to $\varepsilon^l$, the homogeneous EEDF is

$$F_0(\varepsilon) \propto \exp\left[-\left(\frac{\varepsilon}{\varepsilon_0}\right)^m\right], \quad m = 2s + l + 2, \quad \langle\varepsilon\rangle = \varepsilon_0 \frac{\Gamma\left(\frac{5}{2m}\right)}{\Gamma\left(\frac{3}{2m}\right)}. \tag{18d}$$

In the notation of [27], $\nu_m \propto v^p$ and $\delta \propto v^q$, so that $p = 2s + 1$ and $q = 2l$, and their exponent of the velocity is $2m$. The Maxwellian EEDF is the case $m = 1$, and the Druyvesteyn EEDF is the case $m = 2$ with $s = 0$ and $l = 0$. The shape of this EEDF does not depend on the field, and the field determines only $\varepsilon_0$. For $s \leq 1$, Eqs. (11), (12), (15) and (16) give

$$\alpha = \frac{\Gamma\left(\frac{2-s}{m}\right)\Gamma\left(\frac{3}{2m}\right)}{m\,\Gamma\left(1+\frac{1-s}{m}\right)\Gamma\left(\frac{5}{2m}\right)}, \quad \zeta = (2-s)\alpha, \quad \gamma = \left(\frac{1}{2}-s\right)\alpha, \tag{18e}$$

$$\xi = \left[\Gamma\left(\frac{3-s}{m}\right) - \frac{(2-s)\Gamma^2\left(\frac{2-s}{m}\right)}{m\,\Gamma\left(1+\frac{1-s}{m}\right)}\right]\frac{\Gamma^2\left(\frac{3}{2m}\right)}{m\,\Gamma\left(1+\frac{1-s}{m}\right)\Gamma^2\left(\frac{5}{2m}\right)}, \tag{18f}$$

$$\delta = \zeta\alpha + \left(\frac{3}{2}-s\right)\xi. \tag{18g}$$

For $m = 1$, these expressions give $\xi = 0$ and the Maxwellian values of Table 2 for any $s$. For a constant mean free path ($s = 0$, $l = 0$), they give $\alpha = 0.763$, $\gamma = 0.381$, $\zeta = 1.526$, $\xi = -0.250$ and $\delta = 0.789$, which are the LMEA values of Rohlena and Skullerud [10]. For constant collision frequency and $l = 1$ ($m = 2$), $\alpha = \gamma = 2/3$, $\zeta = 5/3$, $\xi = -0.197$ and $\delta = 0.717$, in agreement with Eq. (18). For $l = 0$ and the three power laws used above for the noble gases, the results are as follows (Table 2 lists argon). With $\sigma_m \propto \varepsilon^{-1/2}$ (helium) the EEDF is Maxwellian and $\xi = 0$; with $\sigma_m = \text{const}$ (neon) $\xi = -0.250$; with $\sigma_m \propto \varepsilon$ (argon) $\xi = -1.03$. For neon and argon, the Dufour coefficient of the Davydov–Allis EEDF is about twice that of the EEDF of Eq. (18a) with the same cross section, and its magnitude increases with $m$, as the tail of the EEDF becomes steeper. Unlike the EEDF of Eq. (18a), the Davydov–Allis EEDF has nonzero $\gamma$ and $\delta$, because its mean energy changes with the field.

Rohlena and Skullerud [10] derived Eq. (13) from the spatially inhomogeneous Boltzmann equation and gave the coefficients for a model gas with constant mean free path and for nitrogen. Ingold [12] applied the form (10) to the positive column in neon with coefficients tabulated against the mean energy. Boeuf [2–4] used the same form with coefficients from a two-term Boltzmann solver [14] and from Monte Carlo simulations. These models use the same set of coefficients, Eqs. (11) and (12), and differ in the gas, the geometry, and the source of the homogeneous EEDF; only the theory of [10] goes beyond the LMEA (Section 4).

**Table 1.** Fluid models of electron transport with a non-Maxwellian EEDF.

| | **Pekárek, Mašek, Rohlena [9]** | **Rohlena, Skullerud [10]** | **Ingold [12]** | **Boeuf [2–4]** | **Aleksandrov [19–21]** |
|---|---|---|---|---|---|
| Problem | ionization waves in neon, axial, linear theory | transport theory; constant mean free path and N2 | neon positive column, radial | striations in Ne and Ar, axial, linear theory | swarms, instabilities, streamers |
| Electron equations | density and mean energy | density and mean energy | density and mean energy | density and mean energy | density only; closure in the local field |
| Homogeneous EEDF | Druyvesteyn [11] | two-term solution | two-term solution | two-term solution [14], Monte Carlo | two-term solution |
| Gradient corrections to the EEDF | no | yes: $\nabla n$, $\nabla E$; coefficients along and across $E$ | no | no | yes: $\nabla n$, $\nabla(E/N)$, $\mathrm{div}(E/N)$, $\partial/\partial t$ |
| Ionization | direct and stepwise | not treated | direct, from the mean energy | direct; stepwise in [3] | corrected by the same expansion |
| Role of the density-gradient term | not isolated; low-current wave unstable with Druyvesteyn coefficients | not discussed | inward energy flux, excess ionization on the axis | cause of stratification | no energy flux |

**Table 2.** Coefficients of Eqs. (13) and (14) for model EEDFs and for argon. The rows marked “along E” are the first-order values for gradients along the field (Section 4); all other rows are LMEA values. Empty cells: not given in the source or not used here.

| | $\alpha$ | $\gamma$ | $\zeta$ | $\xi$ | $\delta$ |
|---|---|---|---|---|---|
| Maxwellian, constant collision frequency | 2/3 | 2/3 | 5/3 | 0 | 10/9 |
| Maxwellian, constant mean free path | 2/3 | 1/3 | 4/3 | 0 | 8/9 |
| Druyvesteyn, Pekárek et al. [9] | | | 1.48 | −0.27 | |
| Constant mean free path, LMEA [10] | 0.763 | 0.381 | 1.526 | −0.250 | 0.789 |
| Constant mean free path, along $E$ [10] | 0.690 | 0.586 | 1.526 | −0.111 | 0.388 |
| Tsendin EEDF [25], $\sigma_m \propto \varepsilon^s$ | $\zeta/(2-s)$ | 0 | $5(2s+5)/[6(2s+3)]$ | $-(1+s)\zeta^2/[3(2-s)(3-s)]$ | 0 |
| same, argon, $s=1$ | 7/6 | 0 | 7/6 | −49/108 = −0.454 | 0 |
| Davydov–Allis EEDF [27], $l=0$: argon, $s=1$ | 1.498 | −0.749 | 1.498 | −1.03 | 1.73 |
| Argon, two-term solution, 10–300 Td (this work) | | | 1.25–1.53 | −0.68 to −0.83 | |
| Argon, along $E$, 30–300 Td (this work) | | | | −0.27 to −0.36 | 0.5–0.7 of $\delta_\perp$ |

### 3.3. Closures in our fluid solvers

The implicit solver of [18] computes the electron flux by the Scharfetter–Gummel scheme with the temperature taken at the cell face, and the energy flux by the same scheme applied to the product of density and temperature with the coefficient $5/2 + c_e$. In the continuous limit, these fluxes are

$$\mathbf{\Gamma}_e = -b_e \left( n_e \mathbf{E} + \frac{T_e}{e} \nabla n_e \right), \qquad \mathbf{h}_e = -c\, b_e T_e \left[ n_e \mathbf{E} + \frac{1}{e} \nabla (n_e T_e) \right], \tag{19}$$

with $T_e = 2\langle \varepsilon \rangle / 3$. In terms of Eq. (13), this closure has $\xi = 0$ and $\gamma = 0$, and with $c = 2$ used in the calculations, it has $\zeta = 4/3$ and $\delta = 8/9$, which are the values of a Maxwellian EEDF with constant mean free path. The model contains no density-gradient term, and the striations obtained in [18] were due to the dependence of the ionization rate on electron density. In the PETSc version of this solver (Section 7.3.1), we have introduced one parameter $\theta$, which is the relative difference of the ratios $D_\varepsilon / b_\varepsilon$ and $D_e / b_e$,

$$\begin{gathered} \mathbf{\Gamma}_e = -b_e \left[ n_e \mathbf{E} + \frac{1}{e} \nabla (n_e T_e) \right], \\ \mathbf{h}_e = -c\, b_e \left[ n_e T_e \mathbf{E} + \frac{1 + \theta}{e} \nabla (n_e T_e^2) \right], \qquad c = \frac{5}{2}, \end{gathered} \tag{20}$$

which corresponds to $\xi = (10/9)\theta$ and $\delta = (10/9)(1 + 2\theta)$. In this model, the column at 0.5 Torr and 2.2 mA becomes stratified at $\theta$ between −0.22 and −0.25, which is close to the Druyvesteyn values of Table 2. The parameter $\theta$ changes the Dufour coefficient and the heat conduction simultaneously, and the coefficients $\alpha$, $\gamma$ and $\zeta$ keep their Maxwellian values. The Allis closure requires the four coefficients of Eqs. (11) and (12) as functions of the mean energy.

## 4. First-order theories and the two-dimensional problem

The Allis closure is not consistent at first order in gradients: density and field gradients modify the EEDF, and the corrections contribute to the fluxes at the same order. Rohlena and Skullerud [10] calculated these corrections. Across the field, the coefficients of Eqs. (13) and (14) do not change. Along the field, they are replaced by different values, and terms proportional to the divergence of the field appear,

$$\frac{h_{e\parallel}}{n_e} = \zeta \langle \varepsilon \rangle v_{e\parallel} - \frac{b_e \langle \varepsilon \rangle}{e} \left[ \xi_\parallel \langle \varepsilon \rangle \frac{\nabla_\parallel n_e}{n_e} + \delta_\parallel \nabla_\parallel \langle \varepsilon \rangle + a \frac{\langle \varepsilon \rangle}{E} \nabla \cdot \mathbf{E} \right]. \tag{21}$$

For a constant mean free path, $\xi_\parallel = -0.111$ against $\xi_\perp = -0.250$, and $\delta_\parallel = 0.388$ against $\delta_\perp = 0.789$ (Table 2). We have reproduced these coefficients and calculated them for argon, where the Dufour coefficient along the field is 2 to 3 times smaller in magnitude than across the field between 30 and 300 Td (Table 2) and more than ten times smaller at 1 to 2 Td (Sections 7.2 and 7.3.2). In striations, the gradients are directed along the field, and the Allis closure overestimates the density-gradient term by this factor. The coefficient $a$ of the last term of Eq. (21) is 0.041 for a constant mean free path and 0.02 to 0.05 for nitrogen [10].

Aleksandrov et al. [19–21] developed a hydrodynamic description that contains no energy equation. The EEDF is expanded about the homogeneous solution $F_0$ for the local reduced field,

$$f_0 = n_e F_0 \left(\varepsilon; \frac{E}{N}\right) \left[1 + \sum_{i=1}^{4} b_i(\varepsilon)\, g_i\right], \tag{22}$$

where the four small parameters are the gradients of the density and of the reduced field along the field, the divergence of the field, and the time derivative of the field,

$$g_1 = \mathbf{e} \cdot \nabla \ln n_e, \qquad g_2 = \frac{N}{E}\, \nabla \cdot \frac{\mathbf{E}}{N}, \qquad g_3 = \mathbf{e} \cdot \nabla \ln \frac{E}{N}, \qquad g_4 = \frac{1}{w_0} \frac{\partial}{\partial t} \ln \frac{E}{N}. \tag{23}$$

Here $e$ is the unit vector along the field, $w_0$ is the drift velocity in the homogeneous field, and each function $b_i(\varepsilon)$ satisfies a linear equation with the operator of the homogeneous problem. The drift velocity and the rate constant of any process become

$$\mathbf{w} = \mathbf{w}_0 - \mathbf{e} \sum_{i=1}^{4} \kappa_i\, g_i, \qquad k = k_0 \left[1 + \sum_{i=1}^{4} k_i\, g_i\right], \tag{24}$$

and the electron density obeys the continuity equation with the flux $n_e w - \nabla(D_\perp n_e)$. The longitudinal diffusion coefficient is $D_\parallel = D_\perp + \kappa_1$. The corrections vanish for constant collision frequency, and the corrections to the rate constants of high-threshold processes are large. The description is valid when the energy relaxation length $\lambda_\varepsilon$ is small compared with the gradient length, and the energy relaxation time is small compared with the time scale of the field. The corrections to the EEDF calculated in [10] are the functions $b_1$, $b_2$ and $b_3$ of Eq. (22). The two theories differ in the closure: in [10] the field is eliminated in favor of the mean energy, and the energy equation is kept, whereas in [19–21] the local field remains the parameter and no energy equation is used. The time-derivative term, necessary for moving striations, appears only in [19–21]. The description without an energy equation goes back to Timofeev [28], who assumed isotropic diffusion and thermal diffusion of electrons; Aleksandrov et al. [19–21, 27] accounted for the anisotropy of electron transport and other first-order corrections. The zeroth order of this expansion, with all coefficients being functions of the local reduced field, is now commonly called the local field approximation (LFA). Discharge models that use the LFA usually assume a scalar diffusion coefficient and omit the difference between the longitudinal and transverse diffusion coefficients, along with other same-order corrections.

The review of Aleksandrov et al. [27] summarizes this theory and gives the coefficients $\kappa_1$ to $\kappa_4$ in closed form for the Davydov–Allis EEDF of Eq. (18d), together with numerical values for He, Ar, $N_2$, CO, $CO_2$, $O_2$ and air. The authors state that the equation for the mean electron energy is redundant in a nonequilibrium weakly ionized plasma, because the EEDF and all its moments are determined by the local reduced field. For comparison, they also derived the coefficients from the balance equation of the characteristic energy $\varepsilon_k = eD_\perp/b_e$,

$$\frac{3}{2} n_e \left( \frac{\partial \varepsilon_k}{\partial t} + w \cdot \nabla \varepsilon_k \right) + n_e \varepsilon_k \nabla \cdot w = j \cdot E - n_e \varepsilon_k \nu_u, \tag{24a}$$

where $\nu_u(\varepsilon_k)$ is the frequency of energy relaxation and the current density $j$ contains the drift and the transverse diffusion. This equation has no heat conduction and no density-gradient term; to first order in the density gradient, it is equivalent to Eq. (13) with $\zeta = 1$ in Eq. (13). It gives $D_{\parallel}/D_{\perp} = (1+\hat{\nu}_u)/(1+\hat{\nu}_u+\hat{\nu}_m)$, where $\hat{\nu}_u$ and $\hat{\nu}_m$ are the logarithmic derivatives of $\nu_u$ and of the momentum-transfer frequency with respect to $\varepsilon_k$. The authors note that the result is only qualitatively correct.

The longitudinal diffusion coefficient provides a test of the closures of Section 3, because it is known exactly for the Davydov–Allis EEDF. In a uniform field with a weak density gradient along the field, the energy equation with the flux of Eq. (13) gives a shift in the mean energy proportional to the gradient, and the drift velocity changes accordingly. To first order in the gradient,

$$\frac{D_{\parallel}}{D_{\perp}} = 1 - \frac{\hat{\nu}_m(\zeta + \alpha - 1)}{\alpha(1+\hat{\nu}_u+\hat{\nu}_m)} = 1 - \frac{(2s+1)(\zeta + \alpha - 1)}{2m\alpha}, \tag{24b}$$

where the second form is for the EEDF of Eq. (18d). Only the convection coefficient $\zeta$ and the Einstein ratio $\alpha$ enter; the Dufour and conduction terms contribute at second order. For a constant mean free path ($m = 2$), the exact value from the expressions of [27] is 0.49. The Allis closure with the LMEA coefficients of Eq. (18e) gives 0.58, the Maxwellian values ($\alpha = 2/3$, $\zeta = 5/3$) give 0.50, Eq. (24a) gives 0.75, and Eq. (24b) with the coefficients of [10] along the field (Table 2) gives 0.56 in units of the longitudinal Einstein value, which is 0.51 of the transverse diffusion coefficient. For $\sigma_m \propto \varepsilon^{1/2}$ ($m = 3$), the exact value is 0.29, against 0.50, 0.33 and 0.67 for the first three models. The energy equation with LMEA coefficients therefore reproduces the anisotropy of diffusion to 20 % for a constant mean free path and to a factor of 1.7 for the steeper EEDF. The Maxwellian values are closer in these two cases, but this agreement is not systematic. The coefficients along the field must be taken from the first-order theory. In [27], the transport equations without the energy equation were applied to the domain, attachment, ionization, and thermocurrent instabilities, as well as to the anode-directed streamer; the authors noted that these kinetic instabilities had not been reliably identified with the observed ones.

It is not clear how to apply either theory to striations in a two-dimensional plasma. Both theories define the coefficients relative to the direction of the field that heats the electrons in the reference homogeneous state. In a positive column, the field has two components of different nature. The axial field heats the electrons, and the radial ambipolar field confines them. The radial field exceeds the axial field in the outer part of the cross section [29], so the local field direction does not define the homogeneous state there, and the reduced field at the periphery is not a heating field. In Eqs. (21) and (24), all corrections are directed along the local field, and the gradients across the field enter only through the transverse diffusion. In a stratified column, the gradients of density and mean energy have axial and radial components of the same order, and the condition that $\lambda_\varepsilon$ is small compared with the gradient length must hold in both directions. Across the tube, this condition is violated at low $pR$.

## 5. Energy flow in the kinetic description (angular moments)

The difficulties of Section 4 do not arise when Eq. (3) is solved for $f_0(r, \varepsilon)$. The five coefficients of Eqs. (13) and (14) are replaced by one function of energy, the diffusion coefficient in Eq. (4), and the particle and energy fluxes are obtained from Eq. (6). The distinction between the directions along and across the field disappears, because in the variables of total energy the transport operator, Eq. (8), does not contain the field. The heating and confining components of the field are separated by the equation itself. The density-gradient term in the fluid energy flux expresses that electrons of different energies diffuse at different rates [Eq. (17)]; the angular-moment description resolves this in energy.

The density-gradient term vanishes for Maxwellian electrons. For a non-Maxwellian EEDF, the fluid model with any closure of the form (13) is limited compared with the kinetic solution in $(r, \varepsilon)$: the fluxes of trapped and free electrons, of the body and tail of the EEDF, have different magnitudes and may have different directions, and two moments of the spatial flux do not describe them.

## 6. Published evidence

Published comparisons of fluid closures with kinetic solutions are the following. In the neon positive column of Ingold [12] (0.75 Torr, $R = 1.7$ cm, 10 mA), the moment model reproduces the axial field, the wall potential and the wall current of the radially resolved Boltzmann solution [30] within a few percent, but the radial heat flux, the ionization rate on the axis and the collisional loss on the axis differ by a factor of about two. The net heat flux is the small difference between an outward conduction and an inward density-gradient term, each of which exceeds the convection by two orders of magnitude. Yao et al. [29, 31] solved the kinetic equation in $(r, \varepsilon)$ for the nitrogen positive column and found that the gradient of the mean energy is directed toward the axis, while the particle and energy fluxes are directed toward the wall, and that the flux along the energy axis changes sign at the periphery. Rafatov et al. [32] compared kinetic and fluid models of the argon positive column. Wu et al. [17] analyzed the heat-flux transport equation in a capacitively coupled discharge in helium using particle simulations and found that, at low pressure, nonlocal terms are important and the heat-flux tensor is anisotropic. Boeuf [4] showed that the fluid model of striations does not capture the kinetic resonances. The validity conditions stated in [10] and [21] exclude the regime where the energy relaxation length is comparable with the gradient length.

In the nitrogen positive column of Yao et al. [29, 31] ($R = 1$ cm; 0.05 Torr and 60 mA, 0.5 Torr and 30 mA), the axial field is 2.44 and 5.25 V/cm. At 0.5 Torr, the mean energy is uniform across the core of the column (about 1.3 eV) and peaks near $0.88R$, where the radial field exceeds the axial field. The rate constants on the axis are 2.8 and 3.4 times the local ones. These papers contain no fluid solution.

Rafatov et al. [32] compared the kinetic solution in $(r, \varepsilon)$ with a fluid model in which the EEDF is calculated at each point from the local mean energy, for the argon positive column with $R = 1$ cm at 1, 5 and 10 Torr and the same ratio of pressure to current, 346 Torr/A. In the fluid model, the electron temperature is uniform over the column and decreases only in the space-charge layer near the wall. In the kinetic solution at 1 Torr, the temperature decreases from 3.8 eV on the axis to 1.6 eV at $0.9R$. The radial potential drop differs by about 15 V between the two models: in the kinetic solution, the wall potential is close to the ionization potential of argon, while in the fluid model it is about twice as large. At 5 and 10 Torr, the kinetic rates of excitation and ionization peak at the periphery, near where the radial field exceeds the axial field, whereas the fluid rates decrease monotonically from the axis. The authors conclude that the factorization of Eq. (9) requires both a short energy relaxation length ($pR$ above 3 to 6 Torr cm) and a radial field smaller than the axial field, and that the second condition is violated near the wall at any pressure.

The fluid model of [32] takes the mobility and diffusion coefficient of electrons from the EEDF calculated at each point but sets the energy-flux coefficients equal to 5/3 of them. In Eqs. (11) and (12), this corresponds to $b_\varepsilon = (5/3)b_e$ and $D_\varepsilon = (5/3)D_e$, and Eqs. (15) and (16) give $\zeta = 5/3$, $\delta = (5/3)\alpha$ and $\xi = 0$. The density-gradient term of the energy flux is therefore absent in this model, although the EEDF is not Maxwellian. The energy flux of [32] is the traditional closure applied to non-Maxwellian transport coefficients, and the comparison in [32] does not test the Allis closure of Eqs. (10) to (12).

Yao et al. [15] reconstructed the first three velocity moments of the Boltzmann equation from particle simulations of a capacitively coupled discharge in argon (5 Pa, gap of 2.5 cm, 27.12 MHz, 500 V) without closure assumptions. Electrons gain directed energy in the sheath; this energy is converted into thermal energy near the sheath, transported into the bulk by the heat flux, and lost there in inelastic collisions. The electron temperature gradient is confined within the maximum sheath width and is close to zero in the bulk, whereas the heat flux extends across the sheath and the bulk. The heat flux is therefore not described by heat conduction along the local temperature gradient. The paper contains no fluid solution and does not consider the density-gradient term.

## 7. Demonstration cases

We compare the angular-moment model with the fluid closures for four cases: the positive column in atomic and molecular gases, a one-dimensional capacitive discharge, plasma stratification in fluid models of a DC discharge with electrodes, and striations in a column with periodic boundary conditions. One set of cross sections is used in both models wherever this was possible.

## 7.1. Positive column in atomic and molecular gases

### 7.1.1. Noble gases

The positive column in the noble gases is the classical case in which a moment model was used to describe nonlocal effects. Ingold [12] closed the energy balance of the neon column with the energy flux of Allis [8], which has the form of Eq. (13) with coefficients of the homogeneous EEDF at the local mean energy. His model reproduces the axial field, wall potential, and wall current of the kinetic solution [30], but the radial heat flux, ionization rate, and collisional loss on the axis differ by about a factor of two (Section 6). Recent solutions of the Fokker–Planck kinetic equation for the argon column show why. Rafatov et al. [32] solved it for $f_0(r, \varepsilon)$ with both components of the field ($R$ = 1 cm, 1 to 10 Torr). The wall potential is fixed close to the ionization potential by fast electrons escaping over the potential barrier, while their fluid model gives about twice this value; at 5 and 10 Torr, the excitation and ionization rates peak at the periphery, where the radial field exceeds the axial one. Their fluid model uses the traditional closure, with energy-transport coefficients equal to 5/3 of the electron ones and no density-gradient term (Section 6). The comparison of [32] therefore tests the traditional closure, not the Allis closure. Humphrey and Kolobov [33] solved the same equation for the column driven by alternating current ($R$ = 1 cm, 0.1 to 10 Torr) and found off-axis maxima of the excitation rates, of the metastable density and of the plasma density at $pR$ above 6 Torr cm. Their analysis of the total energy shows that electrons diffuse radially along lines of constant total energy, and that the flux along the energy axis consists of heating by the axial field, directed upward, and cooling by collisions, directed downward.

To see how much the kinetic column depends on the atomic data, we solved our kinetic model (Section 7.1.2) under the conditions of [32] at 1 Torr ($R$ = 1 cm, current 2.89 mA), with the balance of metastable atoms, stepwise ionization, superelastic collisions, and Penning ionization added. With the cross sections and the reactions of [32], the axial field is 1.45 V/cm and the electron density on the axis is $1.9 \times 10^{10}$ $cm^{-3}$; their kinetic solution gives about 2.0 V/cm and $1.4 \times 10^{10}$ $cm^{-3}$, and their fluid solution about 3.3 V/cm. With other shares of the excitation assigned to the metastable level, the field changes between 1.11 and 2.38 V/cm, whereas the electron temperature on the axis, 3.6 to 3.8 eV, and the potential difference between the axis and the wall, 13 to 15 V, change little and agree with the kinetic solution of [32] (3.8 eV and 14.7 V). A fluid model of the noble-gas column can therefore be tested only against a kinetic solution with the same cross sections and the same excited-atom kinetics, as done for nitrogen in Section 7.1.2.

These results show the limits of both fluid closures for noble gases. The traditional closure [32] has no density-gradient term and makes the mean energy follow the local balance of heating and losses, so that the temperature is nearly uniform across the column and the wall potential is set by the temperature near the wall. The Allis closure, Eq. (13), contains the density-gradient term and coefficients obtained from the EEDF, but it keeps the assumption that the EEDF at each point is a function of the local mean energy. Below the excitation threshold in a noble gas, an electron loses energy only in elastic collisions; the fraction $\varkappa = 2m/M = 2.7 \times 10^{-5}$ in argon, and the energy relaxation length of the EEDF body is $\lambda_\varepsilon \approx 55\lambda_m$. This value is obtained with the diffusion coefficient and the loss frequency averaged over the EEDF of our two-term solver below the excitation threshold (at a single energy, the ratio is 110). The length is 5 cm at 1 Torr and 10 cm at 0.5 Torr, five and ten times the tube radius [32, 33]. Under these conditions, the EEDF depends on total energy, as in the limit of Bernstein and Holstein and of Tsendin [22, 23], and the gradient expansion does not apply. The wall potential, determined by electrons that overcome the barrier, and the heat flux, carried by groups of electrons moving in opposite directions, are not functions of the local mean energy and density. Therefore, Ingold's model agrees on the integral quantities but does not test the closure: the axial field and the wall potential are fixed by the current and by the balance of ionization and wall loss, while the local fluxes differ from the kinetic ones by a factor of two.

Rohlena and Skullerud [10] developed their theory with an emphasis on molecular gases. In a molecular gas, vibrational excitation removes energy from the electrons of the EEDF body much faster than elastic collisions do in an atomic gas; the correlation length is shorter, and, as they state, the equations of local hydrodynamics should be adequate. The nitrogen column of Section 7.1.2 illustrates this. Below the threshold of the A state (6.2 eV), the electrons lose their energy almost entirely in vibrational excitation, and $\lambda_\varepsilon \approx 3\lambda_m$: 0.17 cm at 0.5 Torr and 1.4 cm at 0.05 Torr with the cross sections of [29] (0.13 and 1.4 cm with the IST-Lisbon set). At the same $pR = 0.5$ Torr cm, $\lambda_\varepsilon/R$ is 0.17 in nitrogen and 10 in argon. Accordingly, the fluid model with the Allis closure reproduces the axial field, electron density, and potential of the kinetic nitrogen column within 6 to 20 % (Table 3), and at 0.05 Torr, with the IST-Lisbon set, it follows the kinetic profiles, including the radial energy flow. The remaining differences are of the second kind identified in [32]. At 0.5 Torr, $\lambda_\varepsilon \ll R$, they are located near the wall, where the radial field exceeds the axial one: the kinetic mean energy has a maximum at the periphery and decreases toward the wall, while the fluid mean energy increases up to the wall [Fig. 4(c)]. At 0.05 Torr, where $\lambda_\varepsilon \approx R$, the result depends on the cross sections: with the reduced set of [29], the fluid model misses the cooling of the electrons near the wall [Fig. 3(c)].

Figure 2 shows the difference between the two gas types in phase space. Yao et al. [31] analyzed the kinetic solution for a column in a nitrogen-like gas by the streamlines of the electron flux in the plane of radius and total energy. We draw the same lines for our kinetic solutions and add, in the same plane, the radial flux of kinetic energy per unit energy, $\varepsilon \mathcal{I}_r$, whose integral over energy is the radial energy flux compared with the closures in Section 7.1.2. In argon [Fig. 2(a, d)], the phase flux circulates: the streamlines rise near the wall and descend near the axis, around a center at $r \approx 0.45$ cm and a total energy $\mathcal{E} \approx 10$ eV. The energy is carried in two layers moving in opposite directions, and the boundary between them follows a line of constant total energy, 9 to 11 eV, from the axis to $r = 0.8$ cm: the faster electrons carry energy toward the axis, and the slower ones carry it toward the wall. At $0.3R$ the inward part is 3.3 times the outward one, so that the net energy flux is directed to the axis, up the gradient of the mean energy; only at $0.9R$ is it directed to the wall. Such a flux is not a function of the local density and mean energy and their gradients. In nitrogen at 0.5 Torr [Fig. 2(b, e)], the streamlines are nearly vertical: an electron gains and loses its energy at almost the same radius. The boundaries of the layers now follow the bottom of the accessible region, that is, lines of constant kinetic energy: the electrons between 1.5 and 3.3 eV, where the vibrational losses are largest, and those above 10 eV carry energy toward the axis, while those between 3.3 and 10 eV carry it toward the wall. At $0.3R$ and $0.6R$, however, the layers cancel to within 4 %, and the net flux is a small difference of nearly local fluxes, the situation for which a closure in the local moments is designed. At 0.05 Torr [Fig. 2(c, f)], where $\lambda_\varepsilon$ is 1.4 times the radius, the streamlines still rise almost vertically, but the cancellation fails: at $0.6R$ the inward flux is 0.65 of the outward flux, and near the wall, electrons of all energies carry energy outward.

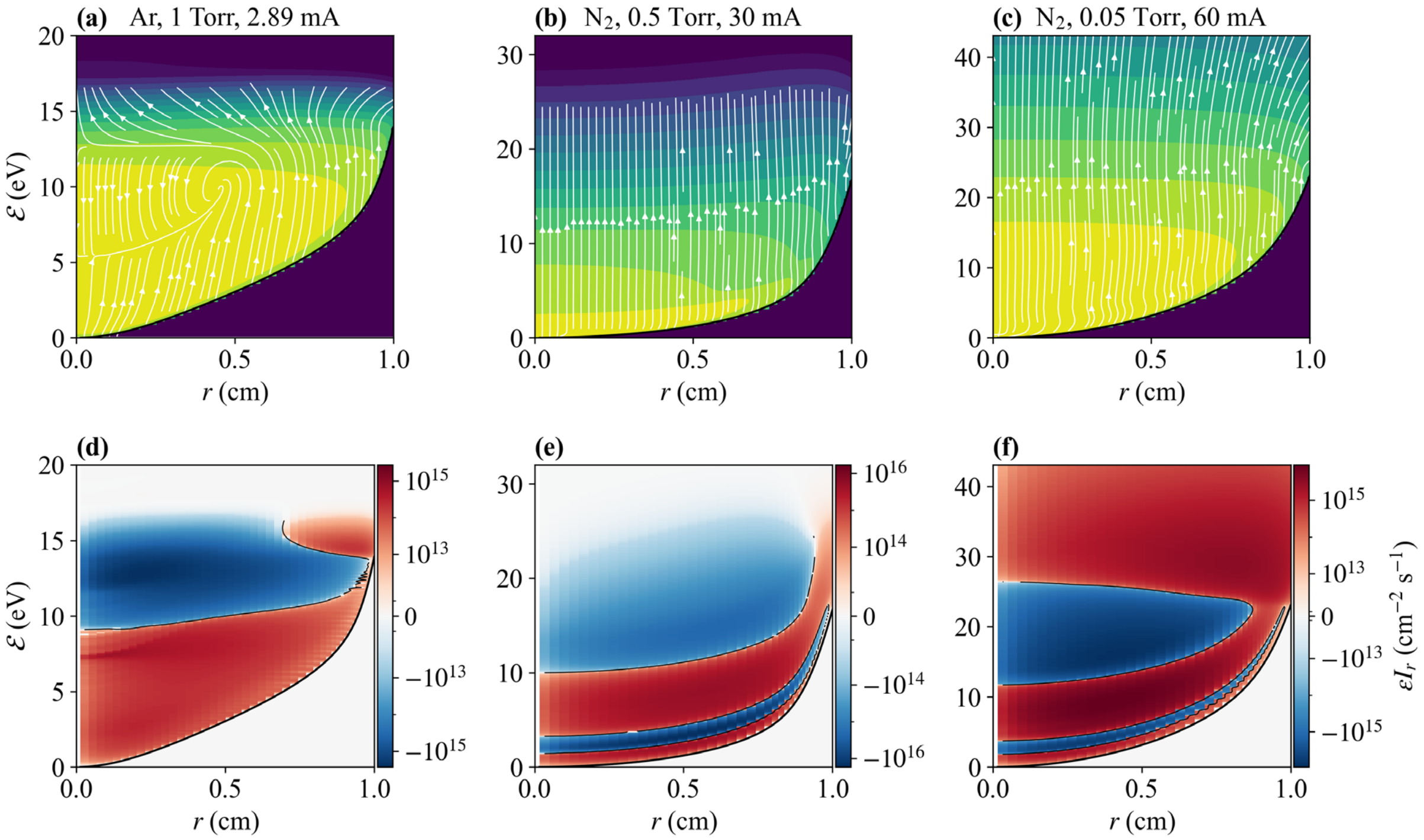

**Figure 2.** Electron fluxes in phase space in the kinetic columns, $R$ = 1 cm: argon at the conditions of [32] (1 Torr, 2.89 mA; cross sections and reactions of [32], Section 7.1.1) and nitrogen at the conditions of [29] with the IST-Lisbon set (0.5 Torr, 30 mA and 0.05 Torr, 60 mA). (a)–(c) Electron density per unit energy in the plane of radius and total energy (color, logarithmic, six decades) and the integral curves $d\mathcal{E}/dr = \mathcal{I}_\varepsilon/\mathcal{I}_r$ of the phase flux (white), as in [31]; the black line is the bottom of the accessible region, $\mathcal{E} = -e\varphi(r)$, with the potential counted from the axis, $\varphi(0) = 0$ (in Figs. 3 and 4 it is counted from the wall). (d)–(f) Radial flux of kinetic energy per unit energy, $\varepsilon\mathcal{I}_r$, in the same plane (red: toward the wall, blue: toward the axis; symmetric logarithmic scale; thin black line: zero), averaged over 0.3 eV. Its integral over energy is the kinetic radial energy flux of Section 7.1.2.

### 7.1.2. Nitrogen

We calculated the nitrogen positive column under the conditions of [29] using a kinetic model and a fluid model that use the same set of cross sections. The kinetic model solves the equation for $f_0$ in terms of radius and total energy (Section 2), including inelastic collisions, ionization, and electron loss at the wall. The fluid model solves the equations for the electron density and mean energy with the fluxes of Eq. (10) and the coefficients of Eqs. (11) and (12), calculated from the homogeneous two-term solution as functions of the mean energy. Both models include drift–diffusion ions and the Poisson equation, and the axial field is found from the given discharge current. Table 3 and Figs. 3 and 4 show the results.

**Table 3.** Nitrogen positive column, $R = 1$ cm: kinetic and fluid solutions with the reduced set of cross sections of [29] and with the full IST-Lisbon set (all vibrational levels and electronic states), and the data of [29]. The fluid solution uses the same cross sections as the kinetic one.

| | Data of [29] | Kinetic, set of [29] | Fluid, set of [29] | Kinetic, IST set | Fluid, IST set |
| --- | --- | --- | --- | --- | --- |
| 0.05 Torr, 60 mA | | | | | |
| E/N, Td | 148 | 243 | 272 | 416 | 417 |
| Electron density on the axis, $10^{10}$ $cm^{-3}$ | 2.6 | 1.60 | 1.36 | 0.89 | 0.92 |
| Potential on the axis, V | ≈ 16 | 23.0 | 26.1 | 23.1 | 23.5 |
| Mean energy on the axis, eV | ≈ 4 | 8.2 | 9.3 | 8.9 | 9.1 |
| Mean energy at the wall, eV | | 4.7 | 7.6 | 5.4 | 4.6 |
| Maximum radial energy flow (flux times radius), fluid to kinetic | | | 1.50 | | 0.91 |
| Energy flux per electron at the wall, eV | | 6.2 | 10.2 | 7.2 | 6.2 |
| 0.5 Torr, 30 mA | | | | | |
| E/N, Td | 33 | 58 | 55 | 127 | 130 |
| Electron density on the axis, $10^{10}$ $cm^{-3}$ | | 1.82 | 1.98 | 1.26 | 1.31 |
| Potential on the axis, V | | 13.7 | 16.4 | 16.7 | 18.5 |
| Mean energy on the axis, eV | ≈ 1.3 | 1.42 | 1.50 | 3.12 | 3.27 |
| Mean energy at the wall, eV | | 2.6 | 6.8 | 2.5 | 3.1 |
| Maximum radial energy flow (flux times radius), fluid to kinetic | | | 2.61 | | 1.99 |
| Energy flux per electron at the wall, eV | | 3.5 | 9.0 | 3.4 | 4.2 |

The fluid model reproduces the integral characteristics of the column: the axial field, electron density, and potential drop agree with the kinetic solution within 6 to 20 %. At 0.05 Torr, the radial electron flux at the wall is the same in both models within 4 %; at 0.5 Torr, the fluid flux is 1.4 times the kinetic one [Fig. 4(d)]. The radial energy flow (flux times radius) differs: its maximum in the fluid model is 1.5 times the kinetic value at 0.05 Torr and 2.6 times at 0.5 Torr, and the energy carried to the wall per electron is 10 eV versus 6 eV and 9 eV versus 3.5 eV.

The radial profiles of the mean energy differ qualitatively. At 0.05 Torr, the kinetic mean energy decreases from 8.6 eV at $0.5R$ to 4.7 eV at the wall, because the fast electrons are lost at the wall, whereas the fluid mean energy remains between 7.6 and 9.3 eV [Fig. 3(c)]. At 0.5 Torr, both models give a uniform mean energy of 1.4 to 1.5 eV in the core and an increase at the periphery, where the radial field exceeds the axial field. The kinetic mean energy peaks at 4.4 eV at $0.89R$, close to the position found in [29], and decreases to 2.6 eV at the wall. In the fluid model, the mean energy increases up to the wall, where it is 6.8 eV [Fig. 4(c)].

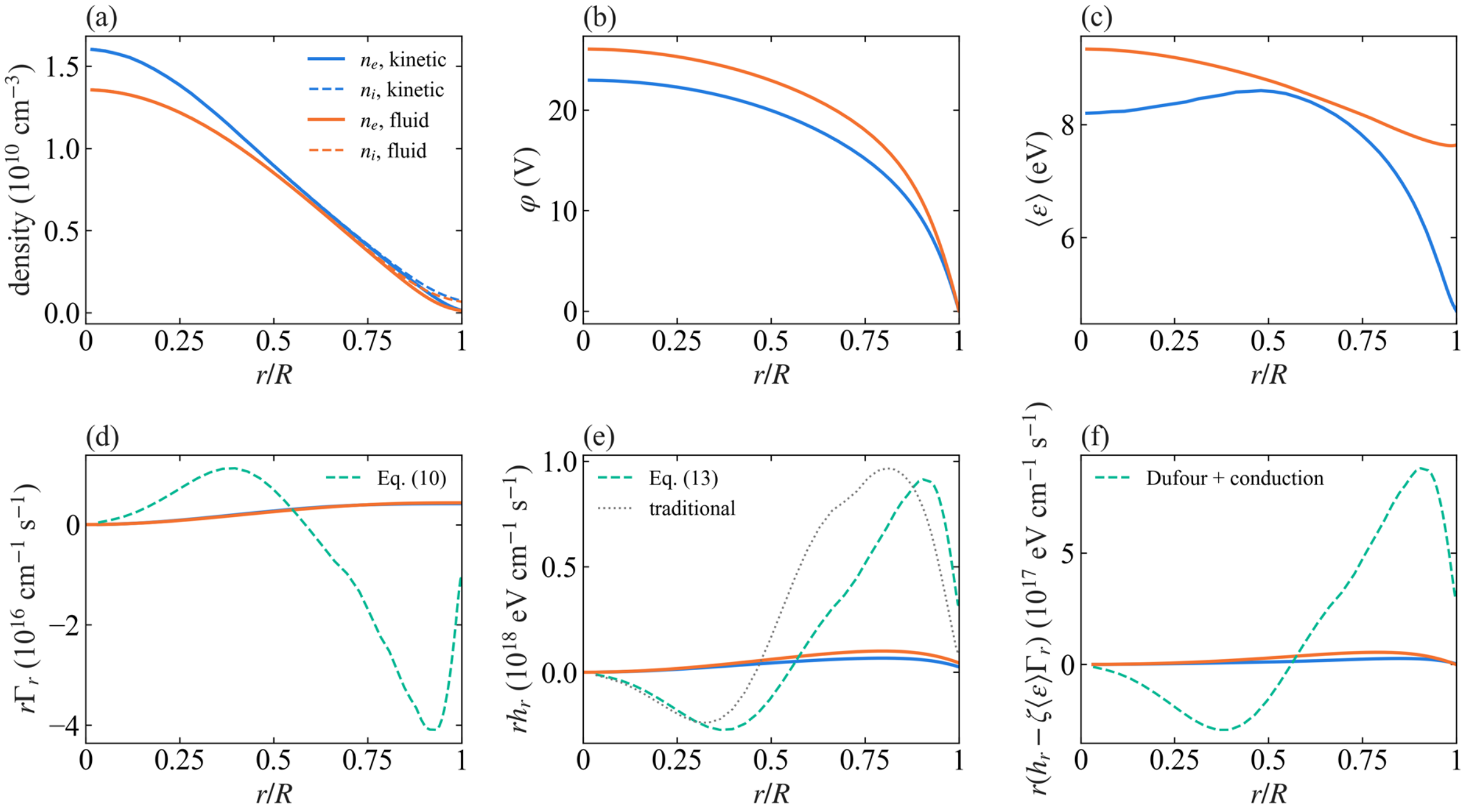

**Figure 3.** Nitrogen positive column, 0.05 Torr, 60 mA, $R = 1$ cm, reduced set of cross sections of [29]: kinetic solution (blue) and fluid solution (orange). (a) Densities of electrons and ions, (b) potential, (c) mean electron energy, (d) radial particle flux, (e) radial energy flux, (f) heat flux; the fluxes in (d–f) are multiplied by the radius. The dashed curves are the closures evaluated on the kinetic profiles of density, mean energy and potential, smoothed with a spline before differentiation: Eq. (10) in (d), Eq. (13) in (e), and the sum of its Dufour and conduction terms in (f). The dotted curve in (e) is the traditional closure on the same profiles.

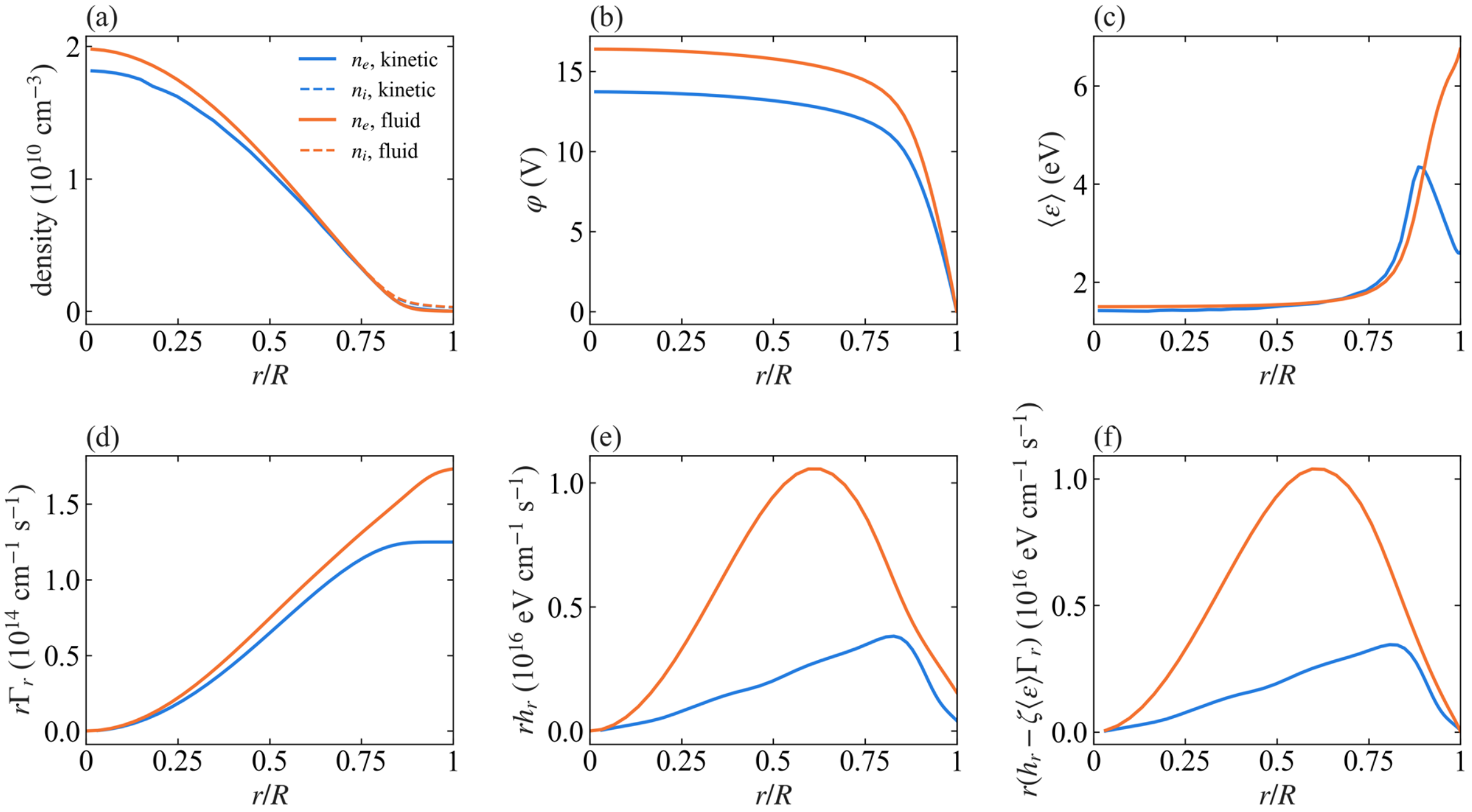

**Figure 4.** The same as Fig. 3 for 0.5 Torr and 30 mA, without the closures evaluated on the kinetic profiles. The kinetic curves in (e) and (f) are smoothed over the sawtooth of the total-energy mesh (step 0.1 eV); the smoothing lowers the maximum in (e) by 6 %, and the ratios of Table 3 are from the unsmoothed data.

The last two columns of Table 3 repeat the two cases with the full IST-Lisbon set of cross sections: ten vibrational levels, thirteen electronic excitation processes and two ionization channels, all from $v = 0$. The kinetic column needs a much higher axial field than with the reduced set of [29]: 6.69 instead of 3.91 V/cm at 0.05 Torr and 20.44 instead of 9.32 V/cm at 0.5 Torr. The electronic states between 7.4 and 13 eV, which the reduced set replaces by the A state alone, remove the electrons of the tail before they reach the ionization threshold, and the axial density at the same current drops by 44 % and 31 %. The fluid model with the same set and the Allis closure is closer to the kinetic solution than with the reduced set: the field differs by 0.4 % and 2.3 %, the axial density by 3 % and 5 %, and the axial potential by 2 % and 11 %. The maximum radial energy flow in the fluid model is 0.9 and 2.0 times the kinetic one, compared with 1.5 and 2.6 with the reduced set. The closure is therefore more accurate when inelastic losses are spread over many levels, as in real nitrogen, but excess energy flux to the wall at 0.5 Torr remains.

At 0.05 Torr, the fluid solution with the IST set follows the kinetic one closely, including the energy and heat fluxes; only near the wall is the fluid mean energy lower, 4.6 against 5.4 eV. The closures evaluated on the kinetic profiles of density, mean energy and potential are far off at this pressure [dashed curves in Fig. 3(d–f)]: with the reduced set, the particle flux of Eq. (10) is directed to the axis beyond 0.6R and reaches ten times the kinetic maximum in magnitude [Fig. 3(d)]; with the IST set, it has the right sign and is six times the kinetic one; and Eq. (13) gives the energy flux with the wrong sign over part of the radius. The agreement of the self-consistent solutions therefore does not mean that the closure is right locally. At 0.5 Torr, this evaluation changes with the smoothing of the kinetic profiles and is not shown. With the IST set at 0.5 Torr, the kinetic mean energy rises from 3.1 eV on the axis to 3.9 eV at $0.89R$ and falls to 2.5 eV at the wall, as with the reduced set, while the fluid mean energy stays at 3.1–3.3 eV. The kinetic energy flux is directed to the axis between $0.36R$ and $0.76R$; the fluid flux is directed to the wall everywhere.

## 7.2. Capacitive discharge in argon

Yao et al. [15] simulated a capacitively coupled plasma in argon with a 1d3v PIC/MCC code and evaluated the first three velocity moments of the Boltzmann equation directly from the particles. They simulated a symmetric discharge (gap 2.5 cm, 5 Pa, 27.12 MHz, 500 V, no secondary emission at the electrodes). The energy equation was split into directed-motion energy and thermal energy, and each term in the three equations was computed separately so each balance could be checked. The resulting picture is as follows. The field gives energy to the electrons in the sheaths. The directed energy is converted into thermal energy near the sheath by pressure–strain interaction and by collisions with the atoms. The thermal energy is carried into the bulk by the heat flux and is lost there in excitation and ionization. The expanding sheath accelerates the electrons, and about 1 % of all electrons cross the gap as beams, producing ionization. Of the pressure–strain term, the deviatoric part dominates the net conversion; the isotropic part, the compression and expansion of the electron gas, is reversible. The temperature gradient is confined to the sheath region and is nearly zero in the bulk, while the heat flux extends across the bulk and is not related to the local temperature gradient. The authors conclude that, under these conditions, local closures cannot express the higher moments in terms of the lower ones. The paper contains no fluid solution, and the heat flux is compared only with Fourier's law, not with a closure that contains the density gradient, Eq. (13); we test that closure below.

High-order velocity-moment models [34, 35] are one way to describe electrons with a non-Maxwellian EEDF in such a discharge. Here, we use the angular-moment models of the PAMAR code [36]. We ran the electron solvers of this code under the conditions of [15], with the same field solver, fluid ions and cross sections in all runs, and accumulated the moments of the distribution function in the code at every time step, so that one RF period gives what the particle method obtains by averaging over many periods. Three angular closures were used: the two-stream (forward–backward) model, in which the electrons move along $x$ only; the Lorentz model, the time-dependent two-term expansion with the inertia of $f_1$ kept; and a hybrid model, in which the electrons above 11 eV are described in $(x, v, \mu)$ on an adaptive octree with anisotropic scattering of the products of the inelastic collisions, and the Lorentz model is used below 11 eV. Table 4 and Figure 5 show the energy balance and the energy fluxes averaged over the RF period.

**Table 4.** Energy balance of the electrons under the conditions of [15] (argon, 27.12 MHz, 5 Pa, 2.5 cm, 500 V) in three angular closures. The fluxes are taken at 0.95 cm from the electrode; $h$ is the energy flux. The power is relative to the two-stream solution.

| | **Two-stream** | **Lorentz** | **Hybrid** |
| --- | --- | --- | --- |
| Temperature $(2/3)\langle\varepsilon_{\mathrm{th}}\rangle$ at the gap center, eV | 1.70 | 1.84 | 1.72 |
| Absorbed power, relative | 1.00 | 0.66 | 0.60 |
| Excitation and ionization, % of the absorbed power | 90 | 88 | 86 |
| Energy flux to the electrodes, % | 17 | 12 | 17 |
| Pressure–strain conversion, % | 34 | 46 | 42 |
| Elastic drag, % | 54 | 46 | 48 |
| Heat flux, % of $h$ | 82 | 73 | 81 |
| Flux of the electrons above 13 eV, % of $h$ | 177 | 148 | 169 |
| Flux of the electrons of 2–13 eV, % of $h$ | −77 | −49 | −69 |
| Electrons above 13 eV, % of the density at the center | 1.8 | 1.3 | 1.3 |

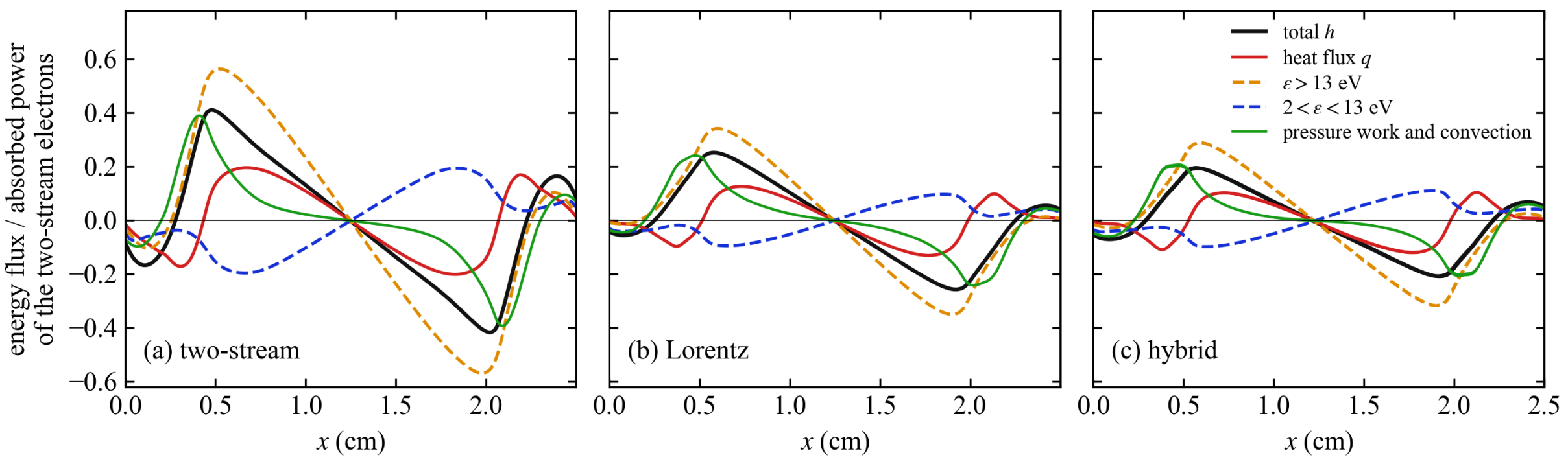

**Figure 5.** Energy fluxes of the electrons under the conditions of [15], averaged over the RF period, relative to the power absorbed by the two-stream electrons: (a) two-stream, (b) Lorentz, (c) hybrid solver. Total energy flux $h$, heat flux q, the sum of the work of the pressure and the convection, and the parts of the energy flux carried by the electrons above 13 eV and between 2 and 13 eV.

All three solutions reproduce the picture of [15]. The work of the field is localized in the sheaths, and the energy flux carries energy into the bulk, where 86 to 90 % of the absorbed power is spent on excitation and ionization; 12 to 17 % leave through the electrodes. The directed energy is converted into chaotic motion near the sheaths by the pressure–strain term and elastic drag in comparable shares. In the bulk, the energy flux is linear in $x$ and vanishes at the center, while the heat flux carries 73 to 82 % of it.

The resolved energy flux shows which electrons carry it. Electrons above 13 eV, 1.3 to 1.8 % of the density at the center, carry 1.5 to 1.8 times the total energy flux toward the center, and electrons between 2 and 13 eV carry 0.5 to 0.8 of it back toward the sheaths. The energy flux is the difference between the fluxes of two electron groups, as described in Section 5. The fast group is fed by the sheaths, not by the local gradients. The bulk temperature varies by about 20 %, between 1.40 and 1.70 eV in the two-stream solution and between 1.8 and 2.2 eV in the Lorentz solution. In the two-stream solution, the heat flux is directed from 1.4 eV toward 1.7 eV, against the temperature gradient. In the Lorentz solution, it is directed down the gradient. A closure of the form (13), in which the flux depends on the local gradients of the density and of the mean energy, cannot describe a flux carried by electrons whose energy is about eight times the temperature and whose source is in the sheaths, nor the return flux of the intermediate group.

The angular closure changes the numbers but not the structure. The Lorentz electrons absorb 0.66 of the power of the two-stream electrons; their fast group carries 148 % of the energy flux against 177 %, and their intermediate group returns 49 % against 77 %. The beams of the two-stream model are never scattered out of the x direction and carry more energy across the bulk. The hybrid solver, which resolves the direction of the fast electrons, gives values between those of the two closures. The same pattern holds at the benchmark point of [37] (13.56 MHz, 22.5 mTorr, 5 cm, 500 V; Figure 6). At 1.9 cm from the electrode, electrons above 13 eV carry 175, 146, and 166 % of the energy flux in the two-stream, Lorentz, and hybrid solvers, and those between 2 and 13 eV return 75, 46, and 67 %. The hybrid numbers are from the last blocks of the two hybrid runs, periods 51–60 and 21–30 after the switch from the Lorentz solution. Neither run is steady. The electrodes take 35 and 28 % more electrons than the ionization produces, and the density at the center falls by about 1 and 0.5 % every 10 periods; the share of the energy flux carried by the fast group changed from block to block between 161 and 180 % at the conditions of [15] and between 166 and 181 % at the benchmark point.

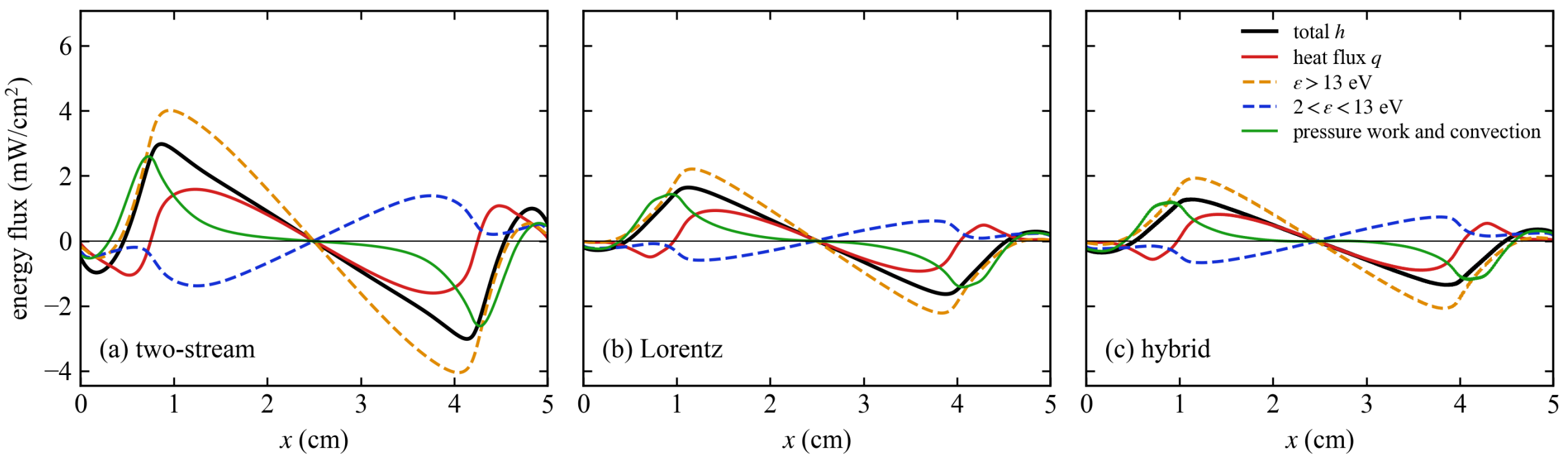

**Figure 6.** Energy fluxes of the electrons at the benchmark point of [37] (argon, 13.56 MHz, 22.5 mTorr, 5 cm, 500 V), averaged over the RF period, in mW/cm$^2$: (a) two-stream solver, periods 1051–1060; (b) Lorentz solver, mean over periods 1411–2770; (c) hybrid solver, periods 21–30 after the switch from the Lorentz solution at period 2770. Curves as in Fig. 5.

Coulomb interactions among electrons, absent in [15], change the bulk of this discharge more than angular closure does. By adding the Landau collision integral for the isotropic part of the distribution to the Lorentz solver, we obtained 3.2 eV at the gap center, compared with 1.8 eV without it, at a density about a third lower. The collisions conserve energy; the temperature rises because cold electrons that gain energy leave the bottom of the potential well, and the EEPF at the center develops a plateau between 2 and 6 eV that ends at the inelastic thresholds. The heat flux increased from 73 to 85 % of the energy flux; the electrons above 13 eV now carry 180 % of it, and those between 2 and 13 eV return 81 %, and the elastic drag converts 65 % of the absorbed power instead of 46 %, while the shares of the energy budget fixed by the fast electrons, the inelastic loss, and the flux to the electrodes changed little. The collisions also remove a slow oscillation of the Lorentz run. Without them, the density at the gap center oscillates by ±7 % about its mean with a period of about 1050 RF periods and an amplitude that did not decay over 2000 periods; with them, the run is steady. Bringing the bulk closer to equilibrium, the collisions among the electrons make the premise of a local closure more plausible for the bulk, but the energy flux is then carried by the fast group even more than without them.

The heat flux of [15] is the full third moment, but it was compared only with the conduction term. The closure can be tested on the kinetic moments as in Section 7.1.2. In one dimension, the gradients are along the field, and Eq. (13) with the parallel coefficients gives the energy flux $h = \zeta\langle\varepsilon\rangle\Gamma - n\frac{b_e\langle\varepsilon\rangle}{e}(\xi_\parallel\langle\varepsilon\rangle\partial_x n/n + \delta_\parallel\partial_x\langle\varepsilon\rangle)$. We evaluated it with $\Gamma$, $n$ and $\langle\varepsilon\rangle = W/n$ of the period-averaged kinetic solutions and with the coefficients along the field of the first-order theory for argon (Section 4) as functions of $\langle\varepsilon\rangle$. The mean energy in the bulk, 2.2 to 3.3 eV, corresponds to 0.8 to 2 Td, where the coefficients vary smoothly: $\zeta = 1.50$, $\xi_\parallel = -0.10$ and $\delta_\parallel = 0.15$ to 0.17. In the decomposition of [15], the convection and the work of the scalar pressure are $(5/3)\langle\varepsilon\rangle\Gamma$, so that the heat flux of the closure is $(\zeta - 5/3)\langle\varepsilon\rangle\Gamma$ plus the Dufour and conduction terms (Figure 7).

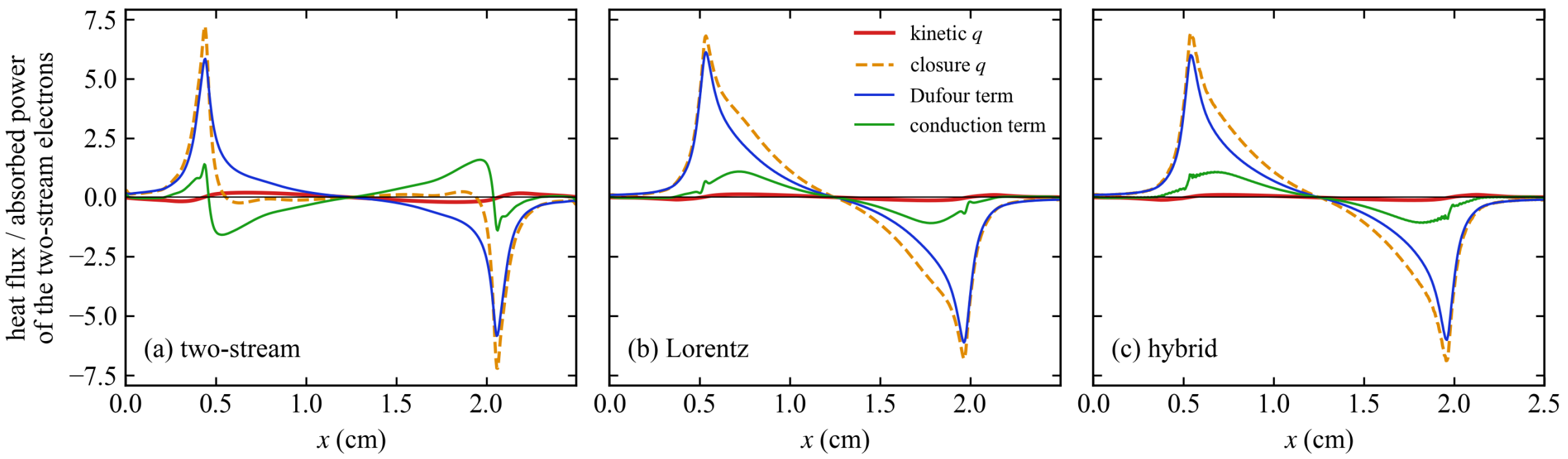

**Figure 7.** Heat flux at the conditions of [15], in the units of Fig. 5: kinetic solution and the closure of Eq. (13) with the parallel coefficients for argon, evaluated on the period-averaged kinetic moments, with its Dufour and conduction terms. (a) Two-stream, (b) Lorentz, (c) hybrid solver.

The closure does not reproduce the heat flux. The non-Maxwellian part of the convection, $(\zeta - 5/3)\langle\varepsilon\rangle\Gamma$, is about 2 % of the kinetic heat flux. The Dufour and conduction terms are large. For the Lorentz and hybrid solutions, the Dufour term in the bulk is 12 to 13 times the kinetic heat flux, and the conduction term is about 7 times, with the same sign, so the closure heat flux is about 20 times the kinetic one. For the two-stream solution, the two terms are each about three times the kinetic heat flux and have opposite signs, so their sum has the wrong sign. Near the sheath edges, where the density gradient is steep, the Dufour term reaches six times the power absorbed by the two-stream electrons. The reason is the scale. At 5 Pa, the momentum-transfer mean free path in argon is 2 cm at 3 eV and 6 cm at 1 eV, comparable with the gap, and the elastic energy relaxation length is several meters, whereas the closure requires both to be small compared with the gradient length. The mobility and diffusion coefficients of the bulk electrons then describe diffusion that does not take place in a gap shorter than the mean free path. The heat flux in a bulk with a nearly zero temperature gradient is therefore not the Dufour flux of a local closure; it is carried by the fast group fed by the sheaths.

The traditional closure, in which the energy-transport coefficients are 5/3 of the particle ones ($\zeta = 5/3, \xi = 0, \delta = (5/3)\alpha$; Section 3.1), has no Dufour term, but its conduction coefficient, $(5/3)\alpha_{\parallel} \approx 1.3$, is eight times $\delta_{\parallel}$. Evaluated on the same profiles, its heat flux in the bulk is 50 to 60 times the kinetic one for the Lorentz and hybrid solutions, and 27 times with the opposite sign for the two-stream solution; with the Einstein ratio of Eq. (11) instead of the one along the field, it is 110 and 120 times. Equation (13) with the parallel coefficients is closer by a factor of three, because its conduction term is smaller and the Dufour term does not compensate it, but both closures fail in the bulk of this discharge by more than an order of magnitude. The failure has the same cause in both: the transport coefficients describe a diffusion of the bulk electrons, whereas the energy is carried by the fast electrons fed by the sheaths. With the coefficients of Eqs. (11) and (12), that is, with the Allis closure, the heat flux evaluated on the same profiles is about 220 and 240 times the kinetic one for the Lorentz and hybrid solutions.

The closures were evaluated on moments averaged over the RF period, while the field, particle flux, and heat flux oscillate within the period, and each expanding sheath launches the fast group as a beam. A fluid model takes the coefficients at the instantaneous local mean energy, i.e. it assumes that the EEDF follows the field. At 5 Pa the bulk electrons lose their energy in elastic collisions in about 2 ms, some $5 \times 10^4$ RF periods, and the electrons above the excitation threshold lose it in inelastic collisions at a frequency of about $3 \times 10^7$ $s^{-1}$, a fifth of the angular frequency of the field. Neither group follows the field: the bulk EEDF is set by the period average, and the fast group is modulated within the period without being in equilibrium with the instantaneous field. Aleksandrov et al. [19, 21] extended the hydrodynamic description of electrons to fields that vary in space and time. The EEDF is expanded to first order about the local-field solution $f_{00}(\varepsilon; E/N)$ in the gradients of the density and of $E/N$, in $\nabla \cdot (E/N)$ and in the time derivative $\partial \ln(E/N)/\partial t$; each term adds a correction to the drift velocity, with coefficients of the dimension of a diffusion coefficient, and to every rate coefficient, and the time-derivative term describes the inertia of the EEDF to first order in $(\nu_{\varepsilon}\tau)^{-1}$, with $\tau$ the time scale of the field ($\omega^{-1}$ for a harmonic field). This description has no balance equation for the mean energy, which Aleksandrov considered unjustified for a weakly ionized nonequilibrium plasma [21], and hence no energy or heat flux: the time variation of the EEDF enters the particle flux and the rates, not a heat flux. Its conditions of validity, $\lambda_{\varepsilon} \ll L$ and $\nu_{\varepsilon}\tau \gg 1$, are the opposite of those in this discharge, where $\nu_{\varepsilon}/\omega$ is $3 \times 10^{-6}$ for the bulk electrons and about 0.2 for the fast ones. The first-order theory of Rohlena and Skullerud [10] is written for steady states. Therefore, first-order theory does not describe the dynamics of energy flow in a CCP. In the angular-moment description, the time derivative of $f_0$ and the inertia of $f_1$ are kept, and the modulation of the fast group within the period and its period average follow from the same equations.

This test case does not yet contain a self-consistent fluid solution. It gives the energy fluxes, resolved in energy, that a fluid closure would have to reproduce, and shows that the closure evaluated on the kinetic profiles fails by an order of magnitude. A fluid run with the closure of Eq. (13) on the same cross sections would show how much of the absorbed power such a model carries into the bulk. However, in our view, such an exercise has a purely academic value.

## 7.3. Plasma stratification in noble gases

### 7.3.1. Fluid model with the density-gradient term of the energy flux

We take the striations of the diffuse DC column in argon of [18]: 0.5 Torr, tube radius 1 cm, gap 14 cm, current about 1.6 mA. We call the fluid model with the energy flux of Eq. (13) and a nonzero Dufour coefficient the Pekárek–Boeuf (PB) model, after Pekárek, Mašek, and Rohlena [9], who used this flux in their theory of ionization waves, and Boeuf [2–4], who showed with a fluid model that the term drives stratification at low currents. The calculations were made with a full-Newton version of the solver of [18], in which the Dufour term enters through the single parameter $\theta$ of Eq. (20). The ionization rate contains the factor that depends on the electron density as in [18], applied to both the ionization source and the corresponding energy loss; in this form the column without the Dufour term ($\theta = 0$) is uniform: $n_e = 7.2 \times 10^9$ $cm^{-3}$, $T_e = 1.5$ eV and $E_z = -2.5$ V/cm on the axis. The runs start from this state with $\theta$ switched on and a small density perturbation.

With $\theta = -0.1$, the perturbation decays. With $\theta = -0.2$ the column stratifies. Figure 8 shows the result for $c = 2$, the value of [18], 50 µs after switch-on; a run with $c = 5/2$ gives the same picture after 200 µs. In both runs, the density maxima are 1.9–2.6 cm apart and the density changes by more than an order of magnitude along the axis ($4 \times 10^9$ to $5 \times 10^{10}$ $cm^{-3}$ for $c = 2$, $2 \times 10^9$ to $8 \times 10^{10}$ $cm^{-3}$ for $c = 5/2$), whereas the electron temperature changes only between 0.7 and 1.5 eV. The column is colder than the uniform one, and the axial field reverses on the anode side of every density maximum [Fig. 8(f)]. The ionization is concentrated in small regions on the axis at the density maxima [Fig. 8(c)]. With $c = 2$, the striations move toward the cathode at about 100 m/s; with $c = 5/2$, they need four times longer to fill the column. The current falls from 1.6 mA to 1.4 mA ($c = 2$) and 1.0 mA ($c = 5/2$). The threshold, between $\theta = -0.1$ and $-0.2$, is close to the Druyvesteyn values of Table 2. The ionization rate density factor is present in these runs. With this factor and $\theta = 0$, the column is uniform at 1.6 to 2.4 mA and stratifies above about 2.5 mA (Section 7.3.2), so that the Dufour term lowers the current at which this column stratifies.

These results are qualitative: the single parameter $\theta$ changes the Dufour coefficient and heat conduction together, and the 224 × 16 cell mesh, with an axial step of up to 0.1 cm in the column, resolves the width of a density maximum (0.4 cm) with only four cells. Kinetic solutions for a periodic column under the same conditions, obtained with a three-dimensional Fokker–Planck solver (two spatial coordinates and energy), which does not use a closure for the energy flux, are given in Section 7.4.

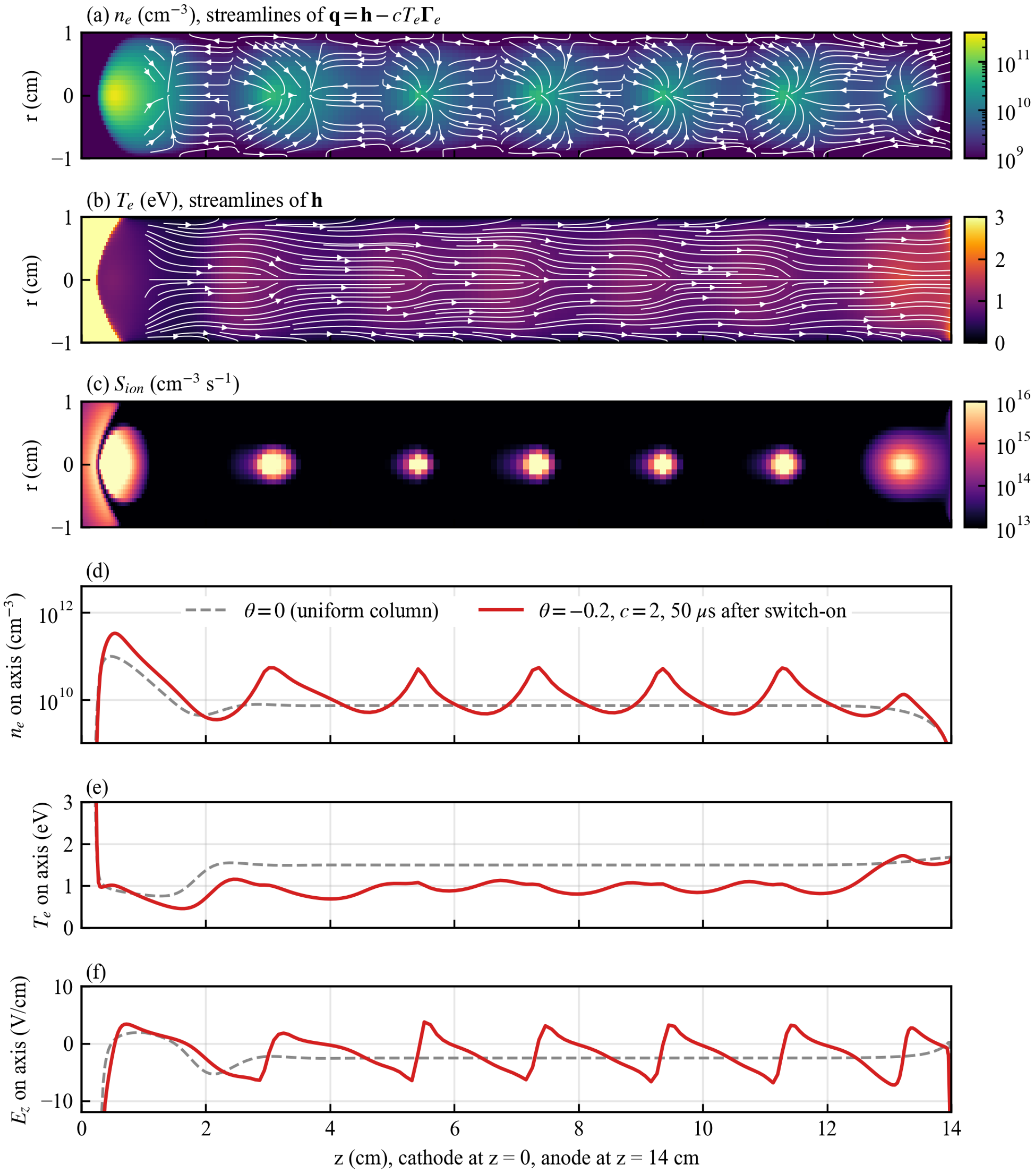

**Figure 8.** Striations in the PB model ($\theta = -0.2$, $c = 2$), argon 0.5 Torr, $R = 1$ cm, 50 µs after $\theta$ is switched on; cathode at $z = 0$. (a)–(c) Electron density, electron temperature and ionization rate in the $(z, r)$ plane, mirrored about the axis; (d)–(f) electron density, temperature and axial field on the axis, with the uniform column at $\theta = 0$ (dashed). White lines: streamlines of the heat flux $q = h - cT_e\Gamma_e$ in (a) and of the energy flux $h$ in (b).

### 7.3.2. Striations caused by the nonlinear ionization rate

The second mechanism of stratification is the nonlinear dependence of the ionization rate on electron density, driven by Maxwellization of the EEDF through electron–electron collisions and stepwise ionization. Arslanbekov and Kolobov [38] described it in a fluid model by an ionization frequency of the Arrhenius form in the mean energy multiplied by $\exp(n_e/n_0)$ for $n_e < n_1$ and by $\exp(n_1/n_0)$ above $n_1$. We use the same column and solver as in Section 7.3.1 and replace the density factor of the ionization rate with this one, with $n_0 = 4 \times 10^9$ $cm^{-3}$ and $n_1 = 3.4 \times 10^{10}$ $cm^{-3}$, applied to both the ionization source and the ionization energy loss. The energy flux is not changed: the Dufour term is switched off ($\theta = 0$, $c = 2$), so that the PB mechanism of Section 7.3.1 is absent. The runs start from the uniform column in Section 7.3.1 with a small density perturbation, and the ballast resistance sets the current.

The column stratifies only in a window of currents: at 2.9 and 4.2 mA, where the density lies between $n_0$ and $n_1$ and the factor depends strongly on it; below and above this window, it is uniform. This agrees with the observation in [38] that striations exist only within a certain density range. Figure 9 shows the case of 2.9 mA, 340 µs after the switch-on. The density maxima are 1.5–2.1 cm apart, and the density on the axis changes by a factor of 5 ($1.0 \times 10^{10}$ to $5.2 \times 10^{10}$ $cm^{-3}$), whereas the temperature changes only between 0.9 and 1.35 eV. The striations move toward the cathode at 500–600 m/s (about 30 kHz), five times faster than the PB striations of Fig. 8. Two features distinguish these striations from the PB ones. The axial field falls to zero behind each density maximum, with a reversal below 1 V/cm in the column against 2 to 4 V/cm in the PB striations [Figs. 8(f) and 9(f)], and the ionization is spread along each striation instead of being concentrated at the density maxima [Fig. 9(c)]. The heat flux in Fig. 9(a) is dominated by heat conduction, and the instability does not need the Dufour term. The PB striations in Section 7.3.1 appear at a lower current, 1.4 mA. This comparison is qualitative: the density factor of [38] is a model, with $n_0$ and $n_1$ chosen to give striations, and a factor of nearly the same form, that of [18], is present in the runs of Section 7.3.1.

We also replaced the density factor of [38] with ionization and excitation rates from a look-up table of the Boltzmann solution, which includes Maxwellization of the EEDF by electron–electron collisions, and added the balance of metastable atoms with stepwise ionization. At 10.8, 61 and 200 mA, the column is uniform, whereas the experiments show striations at these currents [39]. The tabulated rate of direct ionization depends strongly on the electron density ($d \ln k_i / d \ln n_e$ is 3.2 to 5.9 at fixed $T_e$), but direct ionization provides only about $10^{-6}$ of the ionization in these runs. At $E/N$ of 18 to 22 Td on the axis, the column is sustained by the stepwise ionization of metastable atoms (40 to 80 %) and by Penning ionization (20 to 60 %), and the ionization frequency grows more slowly than the electron density, $d \ln \nu_{\text{ion}} / d \ln n_e$ = 0.5 to 0.8.

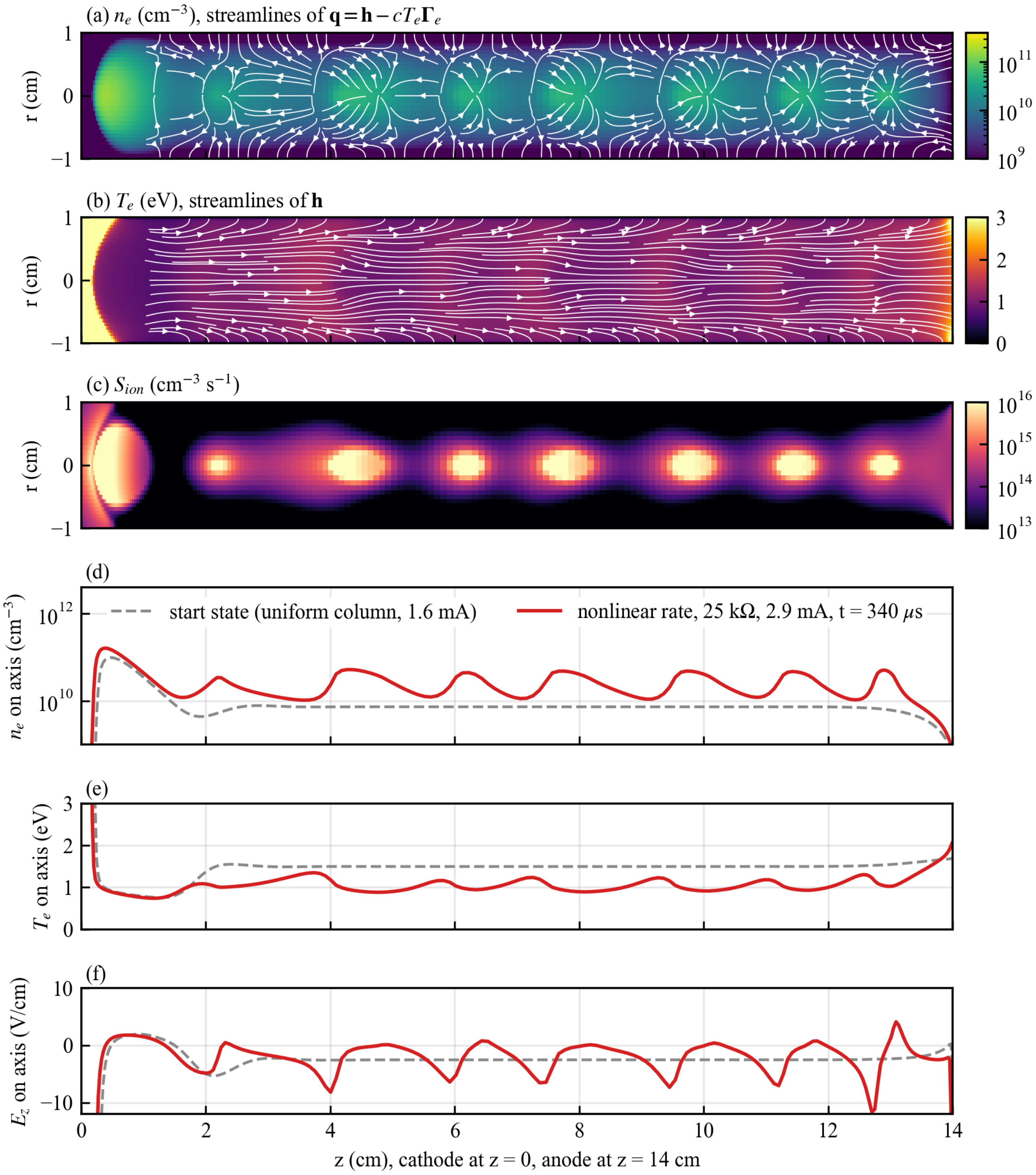

**Figure 9.** Striations caused by the nonlinear ionization rate of [38] ($n_0 = 4 \times 10^9$ cm$^{-3}$, $n_1 = 3.4 \times 10^{10}$ cm$^{-3}$), energy flux without the Dufour term ($\theta = 0$, $c = 2$); ballast 25 kΩ, current 2.9 mA, 340 μs after the switch-on. Panels and white lines as in Fig. 8; dashed lines: the uniform starting column (1.6 mA).

Figure 10 shows the rate and transport coefficients from the two-term solver that produced the look-up table at two fields chosen by the electron energy balance. At 2 Td, 99 % of the heating is lost in elastic collisions at low ionization degree, and the EEDF is of the Davydov–Allis type ($T_e$ = 2.3 eV). At 20 Td, 95 % of the heating is lost to excitation, and the EEDF follows the inelastic energy balance considered by Tsendin [25] ($T_e$ = 3.5 eV). Without collisions among electrons, the Dufour coefficient $\xi$ is −1.11 and −0.65 at the two fields. Its magnitude decreases with increasing ionization degree, and the closure approaches heat conduction alone. At 2 Td, $\xi$ is within 0.01 of zero above an ionization degree of $10^{-3}$. At 20 Td, this is reached only above $3×10^{-2}$, beyond the look-up table [Fig. 10(d)]. The EEDF of the inelastic balance thus requires an ionization degree about two orders of magnitude higher, because collisions among electrons compete there with excitation rather than with the slow energy loss in elastic collisions. The other coefficients change over the same range of ionization degrees. Between $10^{-8}$ and $10^{-3}$, the rate coefficient of direct ionization at 20 Td increases by more than four orders of magnitude, whereas that of excitation increases by a factor of three; at 2 Td, the rate coefficient of excitation increases by six orders of magnitude [Fig. 10(a)]. The look-up table of the runs, with a temperature step of 0.2 eV, underestimates the direct ionization at 20 Td below an ionization degree of $10^{-5}$ (open circles), and a table with a step of 0.02 eV follows the solver. The mobility increases by factors of 6 and 3 at 2 and 20 Td [Fig. 10(b)], and $\alpha$ and $\zeta$ decrease from 1.58 and 1.47 to 0.66 and 0.60 at 2 Td and from 1.31 and 1.24 to 0.93 and 0.85 at 20 Td [Fig. 10(c)].

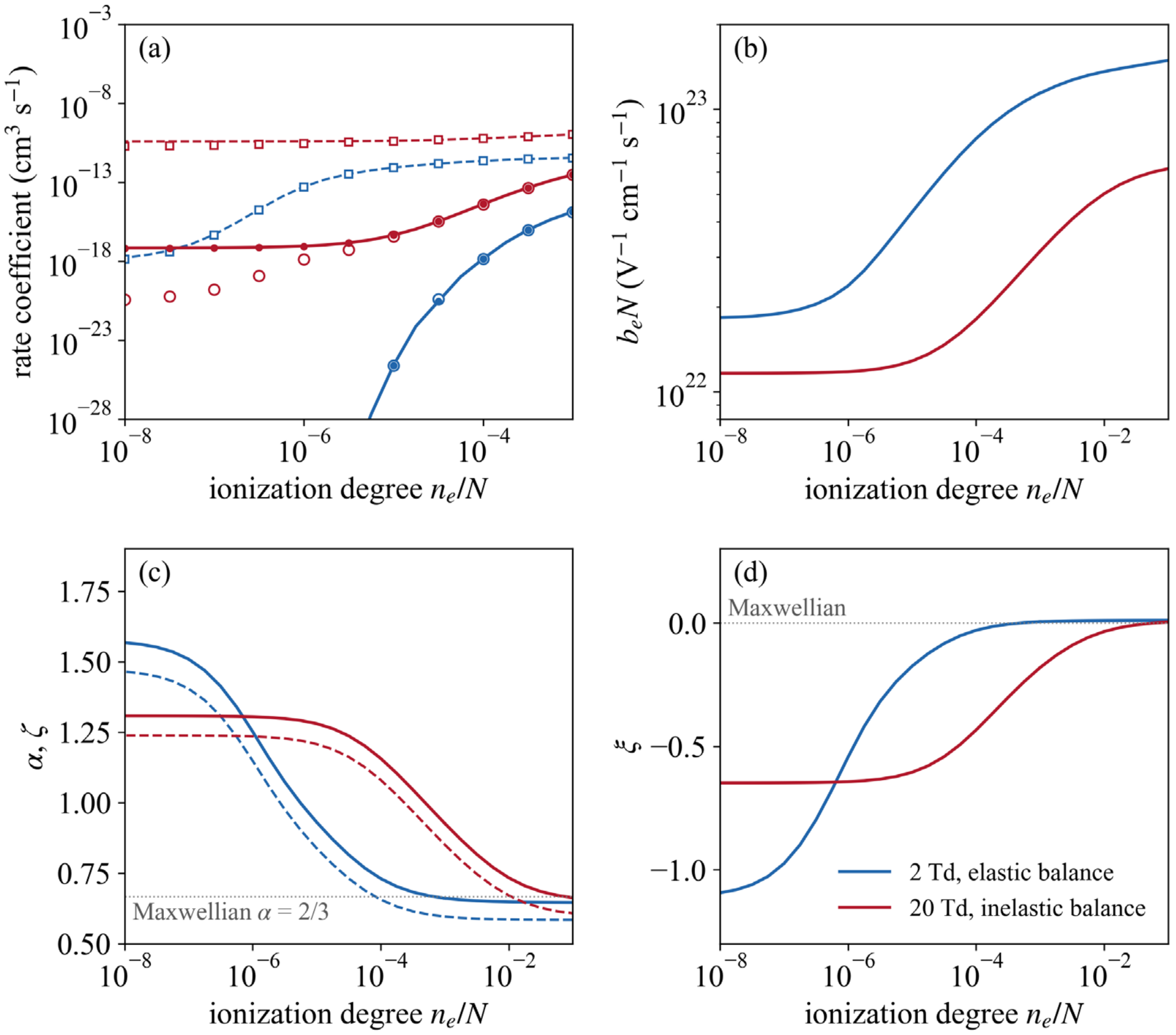

**Figure 10.** Rate and transport coefficients of argon against the ionization degree. (a) Direct ionization $k_i$ (solid lines, circles) and excitation $k_{ex}$ (dashed lines, squares) at fixed $E/N$; lines: two-term solver with electron–electron collisions; open symbols: the look-up table of the runs (temperature step 0.2 eV); dots: a table with a step of 0.02 eV. (b) Electron mobility, (c) $\alpha$ (solid) and $\zeta$ (dashed), and (d) the Dufour coefficient $\xi$ of Eq. (13) at fixed $E/N$, from the two-term solver with electron–electron collisions that produced the look-up table; dotted lines: values for a Maxwellian EEDF. The fields are 2 Td (elastic energy balance, Davydov–Allis EEDF) and 20 Td (inelastic energy balance). In (b)–(d), ionization degrees above $10^{-3}$ are beyond the look-up table; electron–ion collisions are not included in the momentum transfer. The solutions at 2 Td at and above an ionization degree of $10^{-2}$ satisfy the energy balance only within 9 to 46 %.

## 7.4. Striations in a periodic column

### 7.4.1. One-dimensional kinetic and fluid models

We compare kinetic and fluid solutions for the same ionization wave in a periodic column without electrodes. We first consider one period of an infinite column. The distribution function, densities, and fluxes are periodic along the axis, and the potential has the jump $U_L$ over the period $L$, so the mean axial field $U_L/L$ is fixed. There is no radial loss; a uniform loss frequency equal to the mean ionization frequency maintains the mean electron density, so ionization and loss balance over the period, as required for striations in a long column [40]. The kinetic solution is obtained with the hybrid model of [40]: the Fokker–Planck equation for $f_0$ in the plane of $z$ and $\varepsilon$ with the two-level model of argon (excitation at 11.5 eV and direct ionization at 15.8 eV), coupled to the drift–diffusion equation for ions and to the Poisson equation. The fluid solution is obtained using the solver in Section 7.3.1 in the same periodic setting, with the rates and the four transport coefficients of Eqs. (11) and (12) taken from a table of the two-term Boltzmann solution for the same cross sections, that is, with the Allis closure. The conditions are argon at 0.4 Torr, $U_L/L = 5$ V/cm and a mean density of $5 \times 10^8$ $cm^{-3}$. The two models agree in the uniform state, where the kinetic solution gives $T_e = 4.0$ eV (two-thirds of the mean energy) and an ionization frequency of $2.7 \times 10^4$ $s^{-1}$, and the table gives 4.0 eV and $2.8 \times 10^4$ $s^{-1}$.

The period length selects the wave. With $L = 10$ cm, a density perturbation of 25 % decays in both models, at $1.1 \times 10^5$ $s^{-1}$ in the kinetic model and at $1.5 \times 10^5$ $s^{-1}$ in the fluid model with constant coefficients ($\theta = 0$ and $\theta = -0.2$), and moves toward the cathode at 700 and 800 m/s. With $L = 2.5$ cm, where the potential drop over the period, 12.5 V, is close to the excitation threshold, the kinetic perturbation grows at about $1.0 \times 10^5$ $s^{-1}$ and saturates in about 20 µs. In the fluid model with constant coefficients, the perturbation of this length decays at $1.45 \times 10^5$ $s^{-1}$ for $\theta = 0$ and at $5 \times 10^4$ $s^{-1}$ for $\theta = -0.2$, and moves at 435 and 391 m/s. With the transport coefficients of the table, for which the ratio of the energy and particle diffusion coefficients corresponds to $\theta \approx -0.43$, the perturbation grows at $1.1 \times 10^5$ $s^{-1}$ and reaches a periodic state. Table 5 and Fig. 11 compare the two saturated waves.

Table 5. Ionization wave in the periodic argon column (0.4 Torr, $U_L/L = 5$ V/cm, $L = 2.5$ cm, mean density $5 \times 10^8$ $cm^{-3}$): kinetic and fluid solutions. The mean fluxes are averages over the period. The kinetic values are from a mesh with 75 axial cells and 90 energy cells (0.33 eV per cell); the second phase-velocity value is from a mesh with 150 axial cells.

| | Kinetic | Fluid, Allis closure |
| --- | --- | --- |
| Growth rate of the perturbation, $10^5$ $s^{-1}$ | 1.0 | 1.1 |
| Phase velocity toward the cathode, m/s | 930; 710 | 181 |
| Density, minimum to maximum, $10^8$ $cm^{-3}$ | 1.40–11.7 | 1.4–12.6 |
| Axial field, accelerating; reversed, V/cm | 28.1; 2.3 | 19.0; 8.6 |
| Electron temperature, eV | 2.6–4.2 | 1.7–4.5 |
| Temperature maximum to density maximum, cm | 0.50 | 0.02 |
| Mean ionization frequency, $10^5$ $s^{-1}$ | 1.53 | 0.99 |
| Mean electron flux, $10^{15}$ $cm^{-2}$ $s^{-1}$ | 1.9 | 1.8 |
| Mean energy flux, $10^{16}$ eV $cm^{-2}$ $s^{-1}$ | 1.03 | 1.33 |
| Maximum energy flux, $10^{16}$ eV $cm^{-2}$ $s^{-1}$ | 2.3 | 3.1 |
| Power from the field per electron–ion pair, eV | 125 | 180 |

Both waves travel toward the cathode, with one density maximum per period, a strong accelerating field on the cathode side, and a reversed field on the anode side, as in the PB striations of Section 7.3.1. The modulation of the density, $(n_{max} - n_{min})/(n_{max} + n_{min})$, is 0.79 in the kinetic solution and 0.80 in the fluid one, and the mean ionization frequency increases from $2.7 \times 10^4$ $s^{-1}$ in the uniform column to $1.5 \times 10^5$ $s^{-1}$ and $1.0 \times 10^5$ $s^{-1}$. The two solutions differ in phase velocity and in the electron temperature. The kinetic wave moves at about 930 m/s, giving a frequency of 37 kHz, close to the moving striations of [40] obtained with the same two-level model in a 10 cm gap (37 kHz, 2.4 cm). The fluid wave moves at 181 m/s. On a mesh with twice as many axial cells, the kinetic wave moves at 710 m/s (29 kHz), so the fluid wave is about four times slower on the finer mesh and five times slower on the coarser one. In the kinetic solution, the temperature has a narrow maximum of 4.2 eV near the minimum of the field, 0.50 cm on the cathode side of the density maximum [Fig. 11(c)]. In the fluid solution, the temperature maximum of 4.5 eV is wide and coincides with the density maximum, 0.27 cm on the anode side of the field minimum. The kinetic temperature stays above 2.5 eV throughout, while the fluid temperature falls to 1.7 eV near the density minimum.

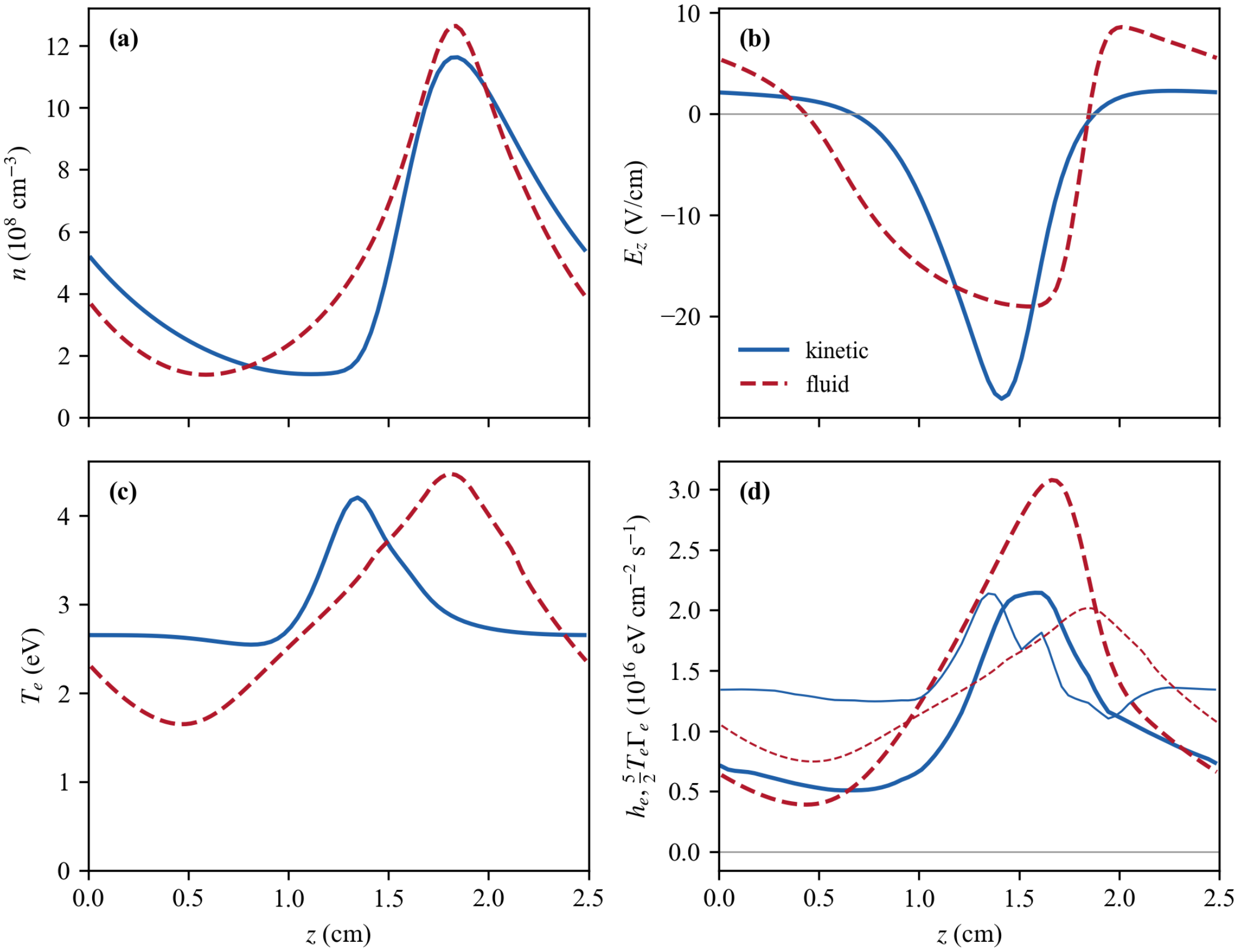

Figure 11. Saturated ionization wave in the periodic argon column of Table 5: kinetic solution (solid lines) and fluid solution with table transport (dashed lines), shifted to the same position of the density maximum. The electrons drift toward larger $z$. (a) Plasma density, (b) axial field, (c) electron temperature, (d) energy flux $h_e$ (thick lines) and convective flux $(5/2)T_e\Gamma_e$ (thin lines). The kinetic fluxes in (d) are filtered over neighboring mesh elements (see the text).

The energy flow averaged over the period is given in the lower part of Table 5. The mean electron flux is $1.9 \times 10^{15}$ cm$^{-2}$ s$^{-1}$ in the kinetic solution and $1.8 \times 10^{15}$ cm$^{-2}$ s$^{-1}$ in the fluid one, so that the power taken from the field, $e\overline{\Gamma}_e U_L/L$, differs by 6 %. This power is spent mostly on excitation and ionization, and it produces 1.5 times more ionization in the kinetic wave (the power per electron–ion pair is about 125 eV in the kinetic solution and 180 eV in the fluid one). In a periodic column, the mean energy flux does not enter the energy balance of the period, which contains only its divergence. It shows how much energy is carried from where the field does work to where the energy is dissipated. The mean energy flux is $1.03 \times 10^{16}$ eV cm$^{-2}$ s$^{-1}$ in the kinetic solution and $1.33 \times 10^{16}$ eV cm$^{-2}$ s$^{-1}$ in the fluid one, i.e., the fluid electrons carry 1.3 times more energy with nearly the same particle flux. Per electron of the mean flux, $\overline{h}_e/\overline{\Gamma}_e$ is 5.4 eV against 7.4 eV. In the fluid solution, this is 1.03 of the convective value $(5/2)\overline{T}_e$ at the mean temperature of 2.9 eV, since the heat flux $q$ changes sign within the period, between $1.3 \times 10^{16}$ and $-0.5 \times 10^{16}$ eV cm$^{-2}$ s$^{-1}$, and nearly vanishes on average. In the kinetic solution, the mean temperature is also 2.9 eV, and the mean energy flux is 0.74 of the convective value, i.e. the mean heat flux is directed toward the cathode. The maximum of the energy flux is $2.3 \times 10^{16}$ eV $cm^{-2}$ $s^{-1}$ in the kinetic solution and $3.1 \times 10^{16}$ eV $cm^{-2}$ $s^{-1}$ in the fluid one [Fig. 11(d)]; in both, it lies between the field minimum and the density maximum.

Figure 12 shows the kinetic solution in the plane of $z$ and $\varepsilon$. In the part of the period where the field is weak, the streamlines of the electron flux are nearly horizontal; the electrons move along the axis with little change of energy. In the strong-field region, between 0.9 and 1.8 cm, the streamlines rise along lines of constant total energy. The potential drop over the period, 12.5 V, is concentrated there, and the electrons reach the excitation threshold at the anode end of this region, where the density maximum is formed. Inelastic collisions return them to low energies, and the streamlines start again from the bottom. The energy flux per unit energy, $\varepsilon \mathcal{J}_z$ [Fig. 12(b)], is concentrated in a band that follows these lines, below 8 eV on the cathode side of the strong field and between 8 and 20 eV at its anode end. The energy flux integrated over energy has its maximum at 1.6 cm, where the electrons have gained the energy but have not yet spent it [Fig. 12(d)]. Only slow electrons carry energy toward the cathode. These are the electrons below 7 eV at the front of the density maximum, where the density gradient is the largest, and the electrons below 2 eV in the reversed field on the anode side of the maximum. Averaged over the period, the cathode-directed part is 1.6 % of the anode-directed part (2.8 % with 150 axial cells); at the front, it reaches $0.14 \times 10^{16}$ eV $cm^{-2}$ $s^{-1}$. The particle flux $\Gamma_e$ obtained from the kinetic solution is uniform within 7 % over most of the period, as required by continuity, but deviates by up to 35 % between 1.35 and 2.0 cm, where the flux jumps between the linear mesh elements. For this reason, the kinetic fluxes are passed through a median filter of five mesh elements and a running mean of three, which lowers the maximum of the energy flux from 2.3 to $2.1 \times 10^{16}$ eV $cm^{-2}$ $s^{-1}$ and does not change the period averages; the numbers in the text and in Table 5 are from the unfiltered data. The filter is applied to the energy flux, its two parts and $(5/2)T_e \Gamma_e$ in Figs. 11(d) and 12(d). A calculation with 150 cells along the axis and 90 cells in energy gave a wave with nearly the same density modulation (0.81 against 0.79) and the same distance of 0.5 cm between the maxima of the temperature and of the density, but a lower speed, 710 m/s, a wider range of the temperature (2.1 to 4.9 eV) and a mean energy flux lower by 11 % (0.81 of the convective value instead of 0.74). A mesh with 75 axial cells and 30 cells in energy gave 700 m/s. The change is not monotonic, and the kinetic wave speed is not converged.

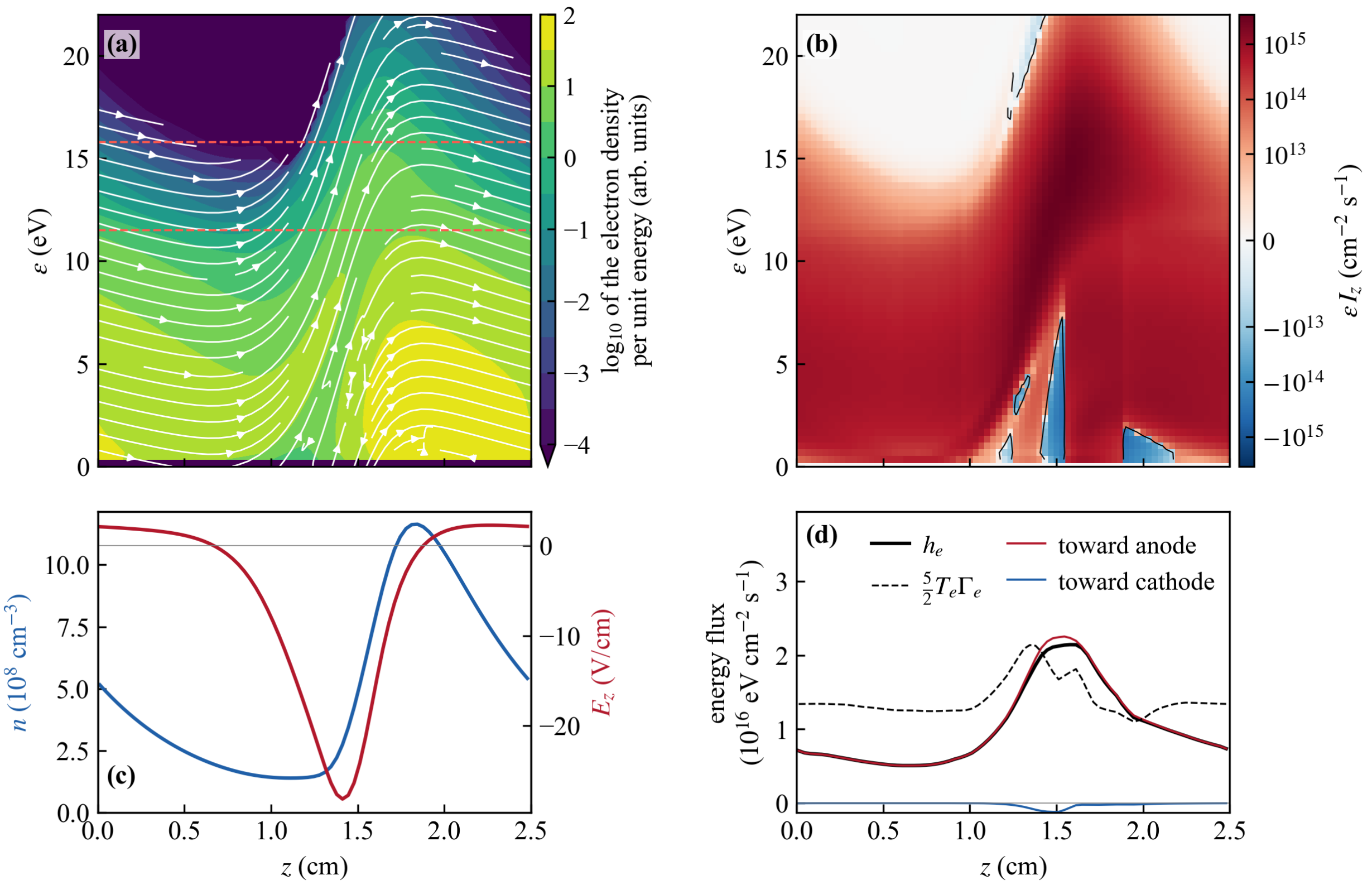

Figure 12. The kinetic solution of Fig. 11 in the plane of $z$ and kinetic energy $\varepsilon$, 40 μs after the start. (a) Electron density per unit energy (color, half a decade per level) and streamlines (white) of the electron flux with the components $\mathcal{I}_z$ and $\mathcal{I}_\varepsilon$; dashed lines: thresholds of excitation and ionization. (b) Axial flux of kinetic energy per unit energy, $\varepsilon\mathcal{I}_z$; red: toward the anode, blue: toward the cathode. (c) Plasma density and axial field. (d) Energy flux $h_e$, its parts directed toward the anode and toward the cathode, and the convective flux $(5/2)T_e\Gamma_e$. The fluxes in (d) are filtered over neighboring mesh elements (see the text).

With the transport coefficients in the table, the fluid model reproduces the instability at the same length, the growth rate within 10 %, the minimum and maximum density within 10 %, and the accelerating field of the saturated wave within a factor of 1.5. Its reversed field is 3.7 times larger than the kinetic one. Models with constant coefficients do not show instability at this length. The fluid model does not reproduce the phase velocity, the position of the temperature maximum, or the energy flux. According to [40], the wave moves toward the cathode because the ionization shifts toward the cathode relative to the density maximum. In the kinetic solution, the mean energy is highest where the field is strongest and decreases before the density maximum because electrons that have crossed the excitation threshold lose energy. In the fluid solution, the temperature balances heating, loss, and the divergence of the energy flux; its maximum is 0.02 cm from the density maximum, and the wave is slow. The energy flux in the fluid model depends on the local density, temperature, and their gradients, and it carries 1.3 to 1.4 times more energy than the electrons in the kinetic solution, which move along lines of constant total energy.

### 7.4.2. Two-dimensional kinetic and fluid models

The one-dimensional model of Section 7.4.1 replaces the radial loss of electrons by a uniform loss frequency. To investigate the radial ambipolar field and the surface charge of the dielectric wall, we solved the kinetic and fluid models in two dimensions for a long column with periodic boundary conditions along the axis; the fluid solver is that of Section 7.3.1. The conditions are argon at 0.5 Torr and $R = 1$ cm. The kinetic run has $L = 7.69$ cm and was continued for 100 µs; the fluid run (PB model of Section 7.3.1) has $L = 7.16$ cm and was run for 1 ms.

The kinetic solution is obtained with our three-dimensional Fokker–Planck solver: the equation for $f_0$ in the two spatial coordinates $z$, $r$ and the energy is discretized on levels of the total energy $\mathcal{E} = \varepsilon - e\varphi$, for which spatial diffusion is exact for any field, with elastic collisions, excitation (11.55 eV), and direct ionization (15.76 eV) of argon. The ions are described by the drift–diffusion equation with the same constant mobility as in the fluid run; the potential is found from the Poisson equation, and the dielectric wall is charged by the electron and ion fluxes. The mesh has $123 \times 16$ cells and an energy step of 0.36 eV. The ionization rate follows from $f_0$ and the cross section.

Both columns maintain three striations that move toward the cathode. The kinetic column saturates after 9 µs, and the ratio of the maximum to the minimum density on the axis stays between 5.4 and 5.6 (modulation 0.69) for the remaining seven periods of the wave. Striations therefore exist in the kinetic column without electrodes and are not driven from the cathode region. The wavelength is 2.56 cm, the mean field is 5.15 V/cm at a current of 1.02 mA, the frequency is 77.7 kHz, and the phase velocity is 1.99 km/s. The electron density on the axis varies between $5.8 \times 10^8$ and $3.2 \times 10^9$ $cm^{-3}$ and $T_e$ between 3.1 and 4.8 eV. The fluid column has a wavelength of 2.39 cm, a mean field of 1.91 V/cm at 1.05 mA, a frequency of 4.5 kHz, and a phase velocity of 108 m/s. On a mesh with twice as many cells in both directions, the kinetic wave has a frequency of 70.6 kHz and a speed of 1.81 km/s, whereas the amplitude and voltage change by less than 2 %. The two columns differ in the mean field because the PB model uses a model ionization rate (Section 7.3.1); the comparison below therefore concerns the structure of the heat flux, not a closure tested on the same cross sections.

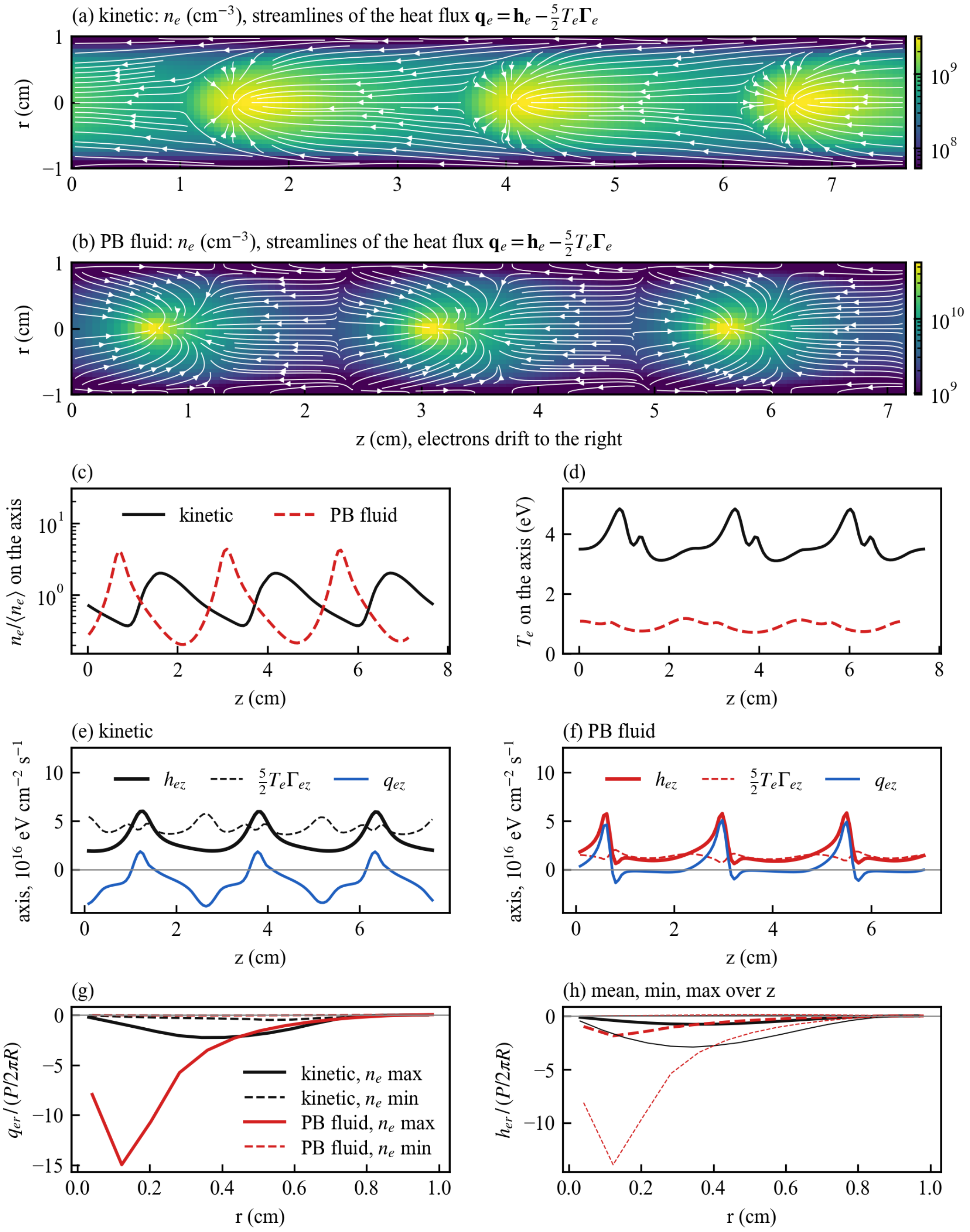

Figure 13. Periodic two-dimensional columns in argon (0.5 Torr, $R = 1$ cm): kinetic solution at 100 µs and PB fluid solution at 500 µs; electrons drift to the right. (a, b) Electron density and heat-flux streamlines. (c) Electron density normalized to its mean over the length and (d) $T_e$ on the axis. (e, f) Axial energy flux, its convective part $(5/2)T_e\Gamma_{ez}$ and the heat flux on the axis. (g) Radial heat flux at the axial positions of the maximum and of the minimum of the plasma density and (h) radial energy flux (mean over $z$, thick lines; extremes over $z$, thin lines), in units of the heating per unit wall area.

Figure 13 shows the density and the heat flux $q_e = h_e - (5/2)T_e\boldsymbol{\Gamma}_e$ in the two columns. In the kinetic solution, electrons carry less energy than $(5/2)T_e$ per particle: averaged over the column, the axial energy flux is 0.72 of $(5/2)T_e\Gamma_{ez}$, which corresponds to 6.5 eV per electron, and the mean axial heat flux is directed against the drift and equals −0.40 of the mean energy flux. The heat flux on the axis is directed along the drift only at the front of the density maximum [Fig. 13(e)]. In the fluid solution, the ratio is 1.33, the mean heat flux is +0.25 of the mean energy flux, and the heat flux is a narrow maximum along the drift at each density maximum [Fig. 13(f)]. The radial heat flux is directed toward the axis in both models [Fig. 13(g)]. It is largest at the density maximum, where it reaches 2.3 times the mean heating per unit wall area at r=0.34 cm in the kinetic solution and 15 times at r=0.12 cm in the fluid solution, and it does not exceed 0.5 of this value at the density minimum. The energy reaching the wall is 2 to 3 % of the heating.

In these runs, the column length imposes the wavelength. Siasko, Gurkova, and Golubovskii [41] treat the periodic positive column as a resonator whose length must be an integer multiple of the resonance length. In our self-consistent model, the field is part of the solution. In columns with one imposed period of 1.0 to 2.9 cm at 1.0 and 0.2 mA, strong waves are obtained when the potential drop per period exceeds the excitation threshold $\varepsilon_1$ = 11.55 eV, and the drop then changes little with the wavelength (12.1 to 14.3 V at 1.0 mA). The column adjusts its mean field so that the electrons gain 10 to 30 % more than the excitation energy per period, which is the condition for S striation. In the 7.69 cm column, the wave maintains a drop of 12.7 to 15.2 V per period at all currents from 0.1 mA to 1 A. We have added the collisions among electrons to the kinetic solver as an isotropic Rosenbluth operator; electron–ion collisions are not included. These collisions have no effect below 3 mA, but at 1 A, the wave amplitude is one third lower than at 1 mA. For the positive column in argon, Yuan et al. [42] showed that electron–electron collisions change the nonlocal EEDF differently from the local one, and that the EEDF, transport, and rate coefficients depend on the ionization degree.

The runs described above include only direct ionization, and their mean field, 31 to 33 Td at 0.5 Torr cm between 1 mA and 1 A, is close to the particle-in-cell results quoted in [43] and two to three times the field measured at currents of 2 mA and above [44]. We have repeated the scan over the current with a fraction $\beta$ = 0.15 of the excitation events producing an electron–ion pair; the new electron appears at zero kinetic energy. The mean field is then 19.2 to 16.9 Td at 0.5 Torr cm, 9.3 to 6.3 Td at 1 Torr cm and 4.0 to 0.94 Td at 3 Torr cm, compared with measured values of about 14 Td, 6 to 10 Td and 2 to 4 Td [44]. The runs were made at $pR$ = 0.5, 1 and 3 Torr cm ($R$ = 1 cm, $L$ = 7.69 cm) and currents from 1 mA to 1.4 A, with collisions among electrons, for 300 μs. All runs started from the column with three striations of 2.56 cm. At the lower field, the column either retains three striations or transitions to two striations of 3.84 cm; other wavelengths are excluded by the column length. Figure 14 compares two columns at 1 Torr cm; the wave properties given below are averaged over 200 to 300 μs.

The runs form two groups. At 0.5 Torr cm up to 0.14 A and at 1 Torr cm up to 10 mA, the column goes over to two striations after 33 to 151 μs. The potential drop per striation is then 11.1 to 11.9 V, that is, 0.96 to 1.03 of $\varepsilon_1/e$, although the reduced field differs by a factor of two between the two pressures (17.9 to 19.2 Td and 9.1 to 9.3 Td). The wavelength agrees with $\varepsilon_1/(e\langle E\rangle)$ = 3.7 to 4.0 cm for the mean field of these columns. The wave is strongly nonlinear: the second harmonic of the electron density on the axis is 0.27 to 0.32 of the first, $T_e$ on the axis varies by 1.5 to 3.0 eV along the striation, and its maximum is displaced by 104° to 120° of the wavelengths toward the cathode from the density maximum. The phase velocity is 0.93 to 1.6 km/s toward the cathode (24 to 41 kHz). At a fixed kinetic energy below the excitation threshold, the EEDF changes along the striation more than at a fixed total energy [Fig. 14(e)]: the ratio of the two variations, which we call the locality ratio, is 0.72 to 0.96. These are the properties of the S striation.

The potential drop per striation length decreases with increasing current from 10.0 to 2.3 V at 3 Torr cm and from 7.5 to 5.2 V at 1 Torr cm and passes the values $2\varepsilon_1/3e$ and $\varepsilon_1/2e$ of the R and P striations. The phase velocity decreases from 590 to 40 m/s (23 to 1.6 kHz), and above 0.1 A the wave is close to harmonic. $T_e$ varies by 0.2 to 0.9 eV (1.3 eV at 3 Torr cm and 1 mA), and its maximum is displaced by 48° to 93° from the density maximum. The locality ratio is 1.2 to 5.5: at a fixed kinetic energy, the EEDF follows the electron density, as for a Maxwellian body with a weakly modulated temperature [Fig. 14(f)]. The ratio increases with the ionization degree, which is $10^{-5}$ to $1.5 \times 10^{-4}$ on the axis in the runs at 0.1 A and above, and with the pressure. The two runs at 3 Torr cm and 1 and 11 mA are intermediate: their second harmonic is 0.25 to 0.29, and their potential drop per striation is 9.0 to 10.0 V.

We have tested the origin of the two groups with further runs. Without collisions among electrons, the columns at 1 Torr cm and 0.11 and 1.1 A go over from three to two striations, with a potential drop of 11.2 V per striation (0.97 of $\varepsilon_1/e$) and the other properties of the first group. The wavelength is not unique: with these collisions, columns starting from two striations keep them at 0.11 to 1.4 A, with a drop of 10.7 to 8.4 V per striation. The potential drop per striation is therefore tied to the excitation threshold only when collisions among electrons are unimportant, and the change from the S striation to a wave with a local body of the EEDF with increasing ionization degree is gradual. Such a wave resembles the striations of the fluid models of Section 7.3.

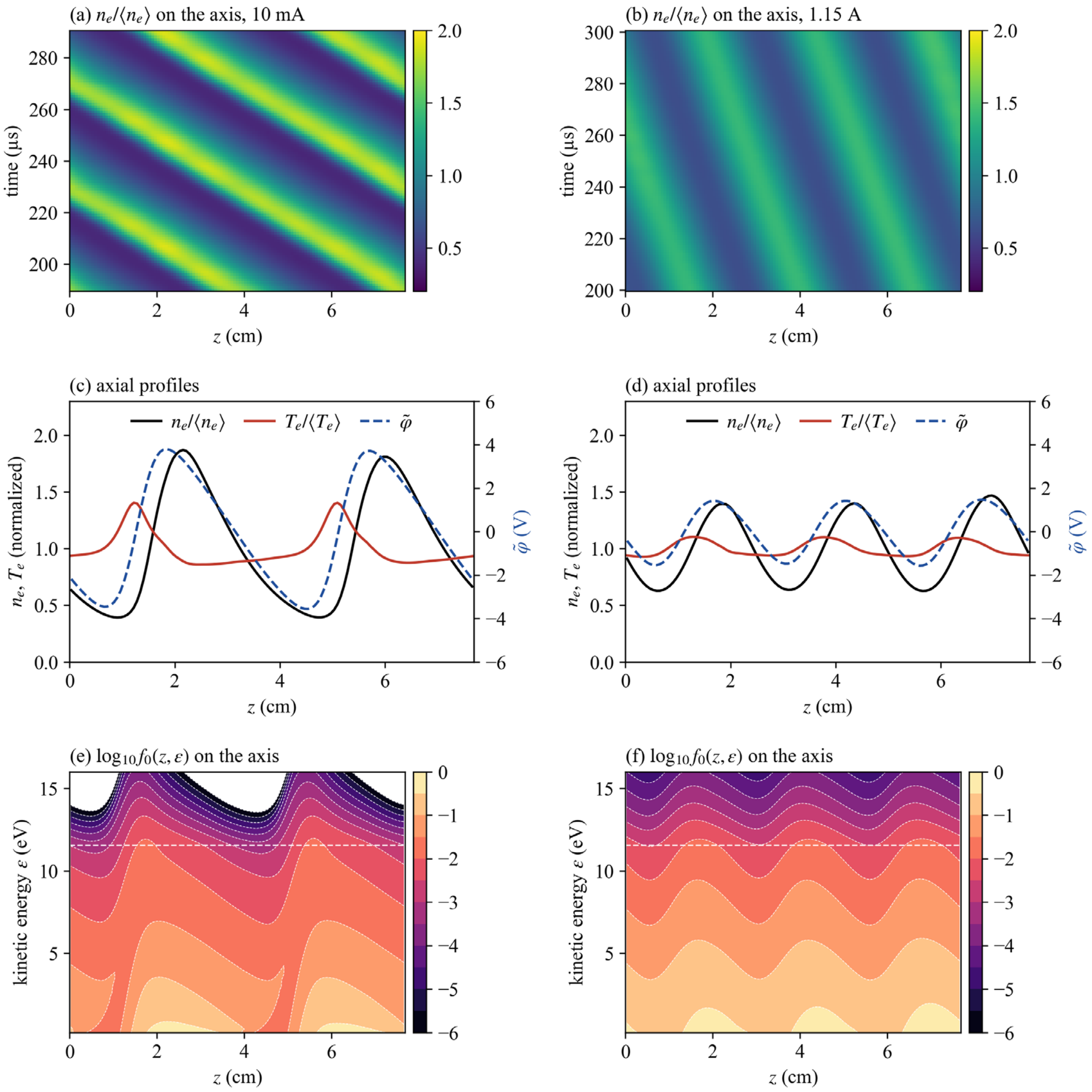

Figure 14. Kinetic periodic columns at $pR = 1$ Torr cm with $\beta = 0.15$: 10 mA (left, two striations) and 1.15 A (right, three striations); the mean field is 9.1 and 6.3 Td. Electrons drift to the right. (a, b) Electron density on the axis against $z$ and time. (c, d) Electron density, $T_e$ and potential on the axis at the end of the run, the density and the temperature normalized to their means over the length; the mean field and the mean over the period are subtracted from the potential. (e, f) EEPF on the axis against $z$ and kinetic energy, normalized to its maximum; dashed line: excitation threshold.

## 8. Discussion

The equations for energy flow in plasmas with non-Maxwellian EEDFs were available from Allis [8] and Pekárek, Mašek, and Rohlena [9], and Rohlena and Skullerud's first-order theory [10] provided the coefficients and conditions of validity. However, most fluid codes for gas discharges did not use them, for several different reasons. First, the Allis closure needs four integrals of the homogeneous EEDF as functions of the mean energy, Eqs. (11) and (12), whereas the common practice is to take the energy mobility and the energy diffusion coefficient equal to 5/3 of the electron ones (the traditional closure), as in [32]. These relations hold for a Maxwellian EEDF and constant collision frequency (Section 3.1), and they set the Dufour coefficient to zero regardless of the EEDF. Second, the Scharfetter–Gummel discretization of the energy flux is usually written as the product of density and temperature with one coefficient, as in our solver [18] (Section 3.3); each flux in Eq. (10) needs its own drift-to-diffusion ratio. Third, in noble gases, the mean energy hardly changes with the reduced field over a wide range of fields (in argon between about 5 and 35 Td), so coefficients tabulated against the mean energy change rapidly, and a closure in the mean energy is ill-conditioned there. Fourth, the density-gradient term matters where the EEDF is far from Maxwellian, at low currents and pressures, and the LMEA itself fails there. This is why Tsendin, who briefly discussed energy flow under the inelastic energy balance [25], treated the low-current striations kinetically [26].

As noted in the Introduction, interest in the energy flow in nonlocal plasma has recently returned from several directions. Boeuf [2–4] showed that the density-gradient term, with coefficients from a local Boltzmann solver, causes instability in fluid models of stratification in noble gases at low currents, and Levko and Raja [7] found the same for radio-frequency discharges. Stratification of ac discharges in noble gases at low currents was studied in [45], and stratification of radio-frequency discharges in argon at higher currents was attributed to the nonlinear dependence of the ionization rate on electron density [46]. Moment analyses of particle simulations of capacitive discharges date back to Surendra and Dalvie [47], who evaluated the terms of the moment equations from PIC/MCC results and found that electron heating is dominated by friction and pressure work. Recent analyses [15, 16] reconstructed the energy flux and found that the heat flux is not related to the local temperature gradient, and Wu et al. [17] analyzed the terms in the heat-flux transport equation. In terms of Eq. (13), these analyses tested only the conduction term; they did not consider the Dufour term, which gives a heat flux without a temperature gradient. Rauf et al. [16] compared the heat flux in their simulations of a nitrogen discharge only with Fourier conduction, the heat flux of the traditional closure, and left the Dufour, Peltier, and thermoelectric transport effects to a future publication.

The test cases of Section 7 show the limits of the Allis closure in nonlocal conditions. A fluid column with the Allis closure on the same cross sections reproduces the axial field, density, and potential within 6 to 20 %, but the maximum of its radial energy flow (flux times radius) is 1.5 to 2.6 times the kinetic one (0.9 to 2.0 with the complete set of cross sections), and it misses the cooling of electrons near the wall. Evaluated on the kinetic profiles at 0.05 Torr, the closure gives a radial particle flux six to ten times the kinetic one in magnitude, with the wrong sign in the outer part of the column for the reduced set, and an energy flux with the wrong sign over part of the radius [Fig. 3(d, e)]; in the capacitive discharge, Eq. (13) with the coefficients along the field overestimates the heat flux in the bulk by a factor of about 20 for the Lorentz and hybrid solutions and gives the wrong sign for the two-stream solution; the traditional closure with the same coefficients overestimates it by a factor of 50 to 60. The reason is the same in both cases. The energy flux is carried by groups of electrons that move in opposite directions: in the capacitive discharge, electrons above 13 eV, 1 to 2 % of the density, carry 1.5 to 1.8 times the total flux from the sheaths, and the electrons between 2 and 13 eV return 0.5 to 0.8 of it. A local relation between the flux and the gradients of two moments cannot describe such a flux. The density-gradient and conduction effects are real and are contained in the kinetic solution, but their fluid form applies only when the energy relaxation length is small compared with the gradient length. In nonlocal conditions, the energy flux must be obtained from the energy-resolved flux of the angular-moment description, Eq. (6), and this is how the results of kinetic codes should be interpreted.

The comparison of Section 7.4.1 extends this conclusion to ionization waves. A fluid model with tabulated transport coefficients reproduces the instability of the periodic column and the amplitude of the saturated wave, but its speed is four to five times lower than the kinetic one, whose value is not converged on the mesh (Section 7.4.1), its temperature maximum lies at the density maximum, and it carries 1.3 to 1.4 times the kinetic energy flux averaged over the period. In phase space, slow electrons carry energy along lines of constant total energy before reaching the excitation threshold, and averaged over the period, less than 3 % of it returns toward the cathode.

The two-dimensional periodic column of Section 7.4.2 adds the radial direction. Striations exist in the kinetic column without electrodes. Along the axis, the kinetic electrons carry 0.72 of $(5/2)T_e$ per particle; in the PB fluid column, which has a different mean field (1.91 against 5.15 V/cm), the ratio is 1.33. The kinetic column selects waves with a potential drop per period 10 to 30 % above the excitation threshold at all currents from 0.1 mA to 1 A; collisions among electrons reduce the wave amplitude but do not make the column uniform. With the additional ionization of Section 7.4.2, this holds only at low currents or without collisions among electrons.

## 9. Conclusions

We have analyzed electron energy transport in weakly ionized collisional plasma using angular moments of the electron distribution function with Lorentz and two-stream closures. The approach rests on the difference between the momentum and energy relaxation of electrons in collisions with atoms. This difference is especially large in noble gases for electrons with energies below the excitation threshold. For these electrons, the energy flow in a nonlocal plasma has peculiarities that fluid models with an energy balance and a heat-flux equation cannot reproduce. The Lorentz approximation for the angular closure yields a Fokker–Planck kinetic equation in a four-dimensional phase space (spatial coordinates and energy), in which the particle and energy fluxes of the fluid models are the two lowest-energy moments of one energy-resolved flux [48]. This equation, rather than a fluid model with any heat-flux closure, is an adequate tool for analyzing energy flow and interpreting the results of PIC simulations [49].

We have shown that the published energy-flux closures form a family defined by four integrals of the local EEDF, and we have compared this family with kinetic solutions in four cases. In the nitrogen column, the fluid model with the Allis closure reproduces the axial field, density, and potential well, but the maximum of the radial energy flow (flux times radius) is 1.5 to 2.6 times that of the kinetic model. For molecular gases, fluid equations for non-Maxwellian EEDFs with properly derived closures for the energy and heat fluxes may be more accurate than for noble gases. In argon capacitive discharge, Eq. (13) overestimates the bulk heat flux by an order of magnitude with the first-order theory coefficients and by two orders of magnitude with the Allis closure coefficients. In argon at 0.5 Torr cm with direct ionization only, kinetic striations exist at all currents from 0.1 mA to 1 A, with a potential drop per period 10 to 30 % above the excitation threshold. In fluid models, ionization waves arise from two mechanisms: the density-gradient term in the energy flux at low currents and the nonlinear dependence of the ionization rate on electron density at higher currents. In the periodic column, the fluid wave with tabulated transport coefficients has a growth rate and amplitude that match those obtained with the FP kinetic solver for the same conditions, but the fluid wave is four to five times slower.

Coulomb collisions among low-energy electrons make the body of the EEDF local, and the heat flux given by Fourier's law becomes more accurate with increasing ionization degree: in argon, the Dufour coefficient changes from −1.11 to zero for the EEDF of the elastic energy balance (2 Td) and from −0.65 to −0.18 for the EEDF of the inelastic balance (20 Td) as the ionization degree increases to $10^{-3}$, and it vanishes for the latter only above $3 \times 10^{-2}$ [Fig. 10(d)]. With a fraction $\beta = 0.15$ of the excitation events producing ionization, the mean field of the kinetic column is close to the measured values, and the column is striated at all currents from 1 mA to 1.4 A. At low currents, the wave is the S type with a potential drop of 0.96 to 1.03 of $\varepsilon_1/e$ per striation length. As current and pressure increase, the drop per striation length decreases to 2.3 V, the wave slows and becomes closer to harmonic, and the body of the EEDF follows the local density. Collisions among electrons thus gradually change the wave type as the current changes.

For electrons with energies above the excitation potential, which drive excitation and ionization in gas-discharge plasmas, the difference between momentum and energy relaxation diminishes and even reverses with increasing electron energy. In this case, an appropriate closure of the angular moments may include a quasi-diffusion closure that combines the Lorentz closure with the two-stream forward–backward approximation [50]. Using fluid models for such electrons is even more questionable, and the angular-moment approach with an adequate closure provides a tool for analyzing and interpreting PIC simulation results instead of fluid models.

## ACKNOWLEDGMENTS

The author acknowledges the NSF EPSCoR FTPP project (OIA-2148653) and the Voyager cluster at CSPAR.

## AI USE DISCLOSURE

The author used Claude (Anthropic) to assist with code development, data analysis, and manuscript preparation, and Grammarly to improve English. The author specified each task, checked the scripts and results, and takes full responsibility for the content.